\documentclass[aps,reprint,superscriptaddress,showkeys,floatfix]{revtex4-2}

\usepackage[T1]{fontenc}
\usepackage{lmodern}
\usepackage{graphicx}
\usepackage{amsmath,amssymb}
\usepackage{adjustbox}
\usepackage{newfloat}
\DeclareFloatingEnvironment[name=Algorithm,placement=t]{algorithm}
\usepackage[noend]{algpseudocode}
\usepackage{xurl}
\usepackage[colorlinks=true,linkcolor=blue,citecolor=blue,urlcolor=blue]{hyperref}

\newcommand{\QE}{QE}
\newcommand{\kingston}{\texttt{ibm\_kingston}}
\newcommand{\prior}[1]{#1^{\mathrm{p}}}

\begin{document}

\title{Parallel, information-efficient characterization of qubit coherence, frequency offset and gate error with calibrated uncertainties and drift detection}

\author{Kanishka Singh}
\affiliation{Joint Quantum Institute, University of Maryland,
College Park, MD 20742, USA}

\begin{abstract}
    Quantum computer performance is strongly dependent on the properties of individual qubits. Quantum cloud providers typically publish calibration data describing these properties at a set point in time, with IBM usually updating within 24 hours. Qubits have been observed to drift over minutes or hours, meaning published values may no longer reflect the device's current state. Quantifying and verifying these changes is important for characterization and for experiments that rely on a stable noise model, but many characterization methods remain resource intensive. We introduce Quantum Canary, an open-source framework that uses 74 circuits and 8,640 shots per qubit to estimate $T_1$, $T_2$, $T_2^*$, frequency offset $\Delta\omega$, and single-qubit gate error $\varepsilon$. It reports an uncertainty for each estimate and a health status per qubit, while executing in one job on an IBM QPU. In simulations with realistic noise, its $2\sigma$ intervals contained the true values for 91.6--97.8\% of qubits across nearly all tested parameters. Canary matched or outperformed IBM's Qiskit Experiments (QE) for seven of eight parameter--platform comparisons, with QE as configured in IBM's tutorial and QE's documentation using 92,000 shots per qubit. Across all 154 operational qubits of an IBM Heron r2 processor, Canary's $T_1$ agreed with QE's estimate once QE's decay floor was fixed, and on average Canary's $T_2$ and $\Delta\omega$ estimates agreed with QE's. However, Canary's $\varepsilon$ was 10--14\% lower than QE's floor-fixed estimate. Canary used 15~s of QPU time compared with QE's 63~s. With its default randomized benchmarking analysis, QE's estimated gate error was 3.9 times IBM's calibrated value; with the decay floor fixed it was 1.1 times, and Canary's estimate was 0.96 times. On IonQ Forte-1, Canary's median gate-error estimate was consistent with IonQ's published value, and per-ion estimates revealed a fourfold difference between ions.
\end{abstract}

\keywords{qubit characterization, quantum computer calibration, randomized benchmarking, noise drift, superconducting qubits, trapped ions}

\maketitle

\section{Introduction}
\label{sec:intro}

Quantum computer performance and computational reliability depend on a few properties per qubit. These include relaxation and dephasing times, frequency offset relative to a drive, and gate and readout errors. Gate errors and coherence times differ between qubits on a chip, and fluctuate in time~\cite{Tannu2019,Murali2019}. In superconducting qubits, for example, the energy-relaxation time $T_1$ fluctuates as two-level-system (TLS) defects move in and out of resonance, with changes on 15-minute timescales~\cite{Klimov2018} and dwell times of hours~\cite{Burnett2019}. On an IBM processor measured daily for nine months, $T_1$ fluctuated about its mean with a standard deviation of 18--33\% of the mean~\cite{Carroll2022}, and on another IBM device $T_1$ and $T_2$ changed within about two hours by more than their measurement uncertainties~\cite{Kandala2019}. IBM recalibrates its devices about once a day~\cite{Dasgupta2020,IBMrefresh} and updates their published properties daily while noting that they may drift faster~\cite{IBMtutorial}. The published description of a device therefore may differ from the device when a job is executing on the QPU, since properties can change on minute to hour timescales~\cite{Klimov2018,Burnett2019,Wilson2020}. 

Specific uses of quantum computers are affected by this more than others. Zero-noise extrapolation, for example, assumes noise that stays constant while data are taken~\cite{Kandala2019}. On an IBM quantum processor its measurements had to be grouped closely in time for this reason~\cite{Kandala2019}. Noise-aware compilers choose qubits from calibration data~\cite{Tannu2019, Murali2019}, but whether fresher data help is an active area of debate. A study found a benefit of up-to-date data in a noisy simulator~\cite{Kurniawan2024} and another demonstrated circuit accuracy improvements of 3--304\% on average and up to 400\% on superconducting quantum processors~\cite{Wilson2020}. A month-long study on five IBM processors, however, reported no statistically significant effect of the time since calibration on circuit fidelity~\cite{Huo2025}. Regardless of the use, a user who depends on a device's state must first measure it, with a known uncertainty, and determine if the properties of the qubits they use have changed since they were last measured.

Many standard tools do this well but require significant resources. Qiskit Experiments (\QE{})~\cite{Kanazawa2023, QEdocs}, for example, provides relaxation, Hahn-echo~\cite{Hahn1950} and Ramsey~\cite{Ramsey1950} experiments and randomized benchmarking (RB)~\cite{Knill2008,Magesan2011,Magesan2012} for qubit characterization and calibration. Using the settings of IBM's benchmarking tutorial and the Ramsey example of the \QE{} documentation~\cite{IBMtutorial, QEdocs}, the five properties studied here take 92,000 shots per qubit. Gate set tomography models a whole gate set self-consistently, but an ambitious one-qubit design uses about 5,100 circuits~\cite{Nielsen2021}, and spectral analysis of repeated circuits detects drift with control of false detections~\cite{Proctor2020}. Lighter checks are narrower. IBM's tutorial for refreshing backend properties measures readout, one- and two-qubit RB, $T_1$ and $T_2$ in about 70~s of processor time, as several jobs, without $T_2^*$, frequency offsets, reported uncertainties or a test for change~\cite{IBMrefresh}. A single-depth screening probe tests gate fidelity against a specification with fewer resources than characterizing it and then testing, but provides no estimate~\cite{Chen2026}. Routines on the control FPGA calibrate a qubit in milliseconds~\cite{Marciniak2026}, and clustering of an operator's calibration records summarizes qubit health~\cite{Deng2025}; both were demonstrated with operator-side access to control hardware or calibration histories. To our knowledge no open-source tool for cloud users estimates $T_1$, $T_2$, $T_2^*$, the frequency offset $\Delta\omega$ and the gate error $\varepsilon$ of every qubit in one short job, each with an uncertainty validated in simulation for $T_1$, $T_2$, $\Delta\omega$, and $\varepsilon$, together with a check of its own model and a test for change.

Quantum Canary is such a check (Fig.~\ref{fig:arch}, Algorithm~\ref{alg:canary}). It runs 74 single-qubit circuits for a total of 8,640 shots per qubit, with delays and sequence lengths set from the provider's calibration, and fits each probe with its respective noise model. Every estimate has an uncertainty, every fit a $\chi^2$ test and every qubit a GREEN, YELLOW or RED health status. A Holm-corrected $z$ test compares checks. No two connected superconducting qubits are characterized at the same time to reduce crosstalk, and uncoupled qubits share circuits. We test Canary on 1,000 simulated qubits whose noise follows its model, and we benchmark Canary against \QE{} as configured in IBM's tutorial~\cite{IBMtutorial,Kanazawa2023,QEdocs} on 1,000 qubits simulated with phenomena including drift, slow dephasing, coherent gate error, and stale calibration outside that model. Furthermore, we ran an alternating sequence of Canary and \QE{} on all 154 operational qubits of IBM's 156-qubit Heron r2 processor \kingston{}~\cite{IBMcomputers}. Canary took 15~s of QPU time to characterize all 154 qubits, and \QE{} took 63~s. \QE{}'s default randomized benchmarking analysis, which leaves the decay floor free, estimated gate errors 3.9 times IBM's calibrated value; with the floor fixed it gave 1.1 times, compared to Canary's 0.96. We demonstrate Canary characterizing the gate error of ten ions of IonQ Forte-1 across four runs. IonQ's native gates on Forte are GPi, GPi2 and ZZ~\cite{IonQGates}. With no delay instruction, which the relaxation, Ramsey and echo probes require, Canary was limited to estimating only gate error there. With seconds-long coherence times~\cite{IonQForte}, those probes would take nearly twelve hours per check (Table~\ref{tab:nisq}). Quantum Canary is a low-cost, efficient framework for qubit characterization and drift detection; it does not replace comprehensive characterization, and we do not test whether its reports improve downstream quantum workflow results. Table~\ref{tab:notation} lists the notation, and the code and data are openly available~\cite{Canaryrepo}.

\begin{table}[t]
\caption{Notation and abbreviations.}
\label{tab:notation}
\centering
\footnotesize
\begin{tabular}{lp{0.66\columnwidth}}
\hline
Symbol & Meaning \\
\hline
$T_1$ & Energy-relaxation time \\
$T_2$ & Hahn-echo dephasing time (reported as $T_2$) \\
$T_2^*$ & Ramsey dephasing time \\
$\Delta\omega$ & Frequency offset, drive minus qubit frequency (rad/s); $\Delta\omega/2\pi$ in Hz \\
$\varepsilon$ & Gate error per physical pulse ($\sqrt{X}$ or $X$; GPI2 or GPI on IonQ) from RB \\
$r$ & Mean physical pulses per compiled Clifford, $20/24$ \\
$m$, $m_{\max}$ & Clifford sequence length; longest length \\
$p$ & RB decay parameter, $p = 1 - 2r\varepsilon$ \\
$D(m)$, $A$ & RB difference signal and its amplitude, Eq.~(\ref{eq:rb}) \\
$\tau$, $\tau_{\min}$ & Delay; shortest Ramsey delay \\
$N$ & Shots per circuit \\
$e_{01}$, $e_{10}$ & Readout errors $P(0|1)$ and $P(1|0)$ \\
$\prior{x}$ & Prior value of $x$ from the provider's calibration \\
$\sigma_x$ & One-standard-deviation uncertainty of $x$ \\
$\chi^2/\nu$ & Reduced chi-square of a fit with $\nu$ degrees of freedom \\
$z$ & Standardized difference, (estimate $-$ reference)/$\sigma$ \\
$\alpha$ & Family-wise significance level of the drift test, 4.55\% \\
\hline
Abbreviation & Meaning \\
\hline
\QE{} & Qiskit Experiments \\
RB & Randomized benchmarking \\
SC, TI & Superconducting, trapped ion \\
NISQ & Noisy intermediate-scale quantum; here, the simulated regime with noise outside Quantum Canary's model \\
TLS & Two-level-system defect \\
QPU & Quantum processing unit \\
CI & Confidence interval \\
LoA & Bland--Altman limits of agreement \\
CRB & Cram\'er--Rao bound \\
OU & Ornstein--Uhlenbeck process \\
C1--C3, \QE{}1, \QE{}2 & The five steps of the IBM hardware run \\
\hline
\end{tabular}
\end{table}

\section{Methods}
\label{sec:method}

\subsection{Probe circuits}
\label{sec:probes}

\begin{figure*}[t]
\centering
\includegraphics[width=\textwidth]{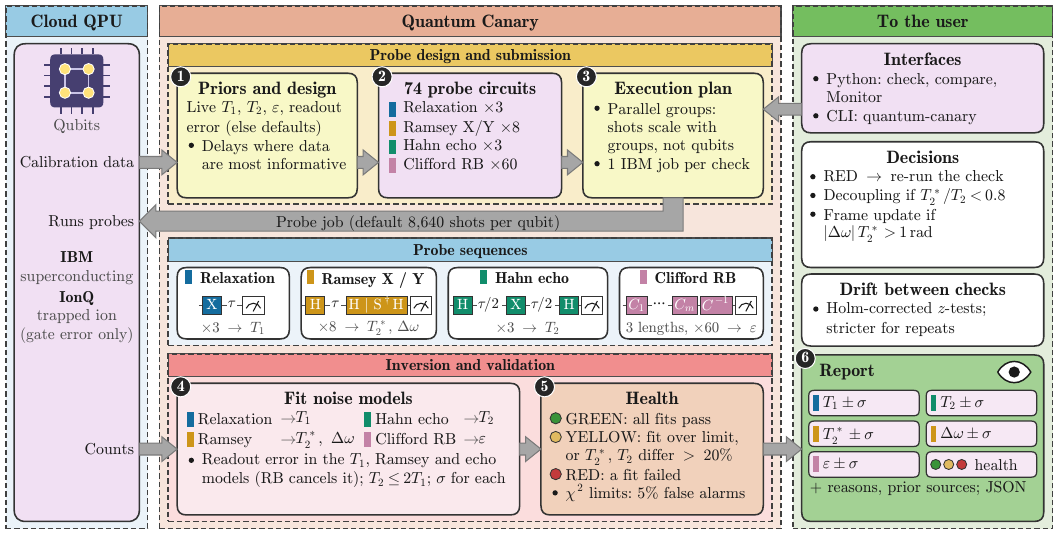}
\caption{Quantum Canary. (1) Priors ($T_1$, $T_2$, $\varepsilon$ and readout error) from the provider's latest calibration, or architecture defaults, set the probe delays and sequence lengths. (2) 74 single-qubit probe circuits per qubit (Table~\ref{tab:probes}). (3) Qubits that are not coupled share circuits, so the shots executed grow with the number of groups (at most two on a bipartite coupling map such as IBM's heavy-hex lattice), not with the number of qubits; on IBM a check is one job. (4) Each probe is fitted with its own noise model; readout error enters the relaxation, Ramsey and echo models, and in RB it only rescales the amplitude of the difference signal. (5) The health status: RED if a fit failed, otherwise from each fit's $\chi^2/\nu$ and the agreement of $T_2^*$ with $T_2$. (6) The report: every parameter with its uncertainty, the status with its reasons, the sources of the priors, and advice on dynamical decoupling and frame updates. Checks are compared with Holm-corrected $z$ tests. On IonQ hardware only the RB probe runs.}
\label{fig:arch}
\end{figure*}

A check designs its circuits from priors, the provider's latest $T_1$, $T_2$, gate error and readout errors $e_{01}$ and $e_{10}$ (Fig.~\ref{fig:arch}, Algorithm~\ref{alg:canary}). Relaxation circuits prepare $|1\rangle$ and wait a time $\tau$. Ramsey circuits apply a Hadamard gate, wait, and measure along $x$ (a second Hadamard) or $y$ ($S^\dagger$ and a Hadamard). Echo circuits refocus with an $X$ gate at $\tau/2$. RB circuits apply $m$ Cliffords drawn uniformly from the 24 single-qubit Cliffords, then the Clifford that returns the qubit to $|0\rangle$ (even-numbered sequences) or $|1\rangle$ (odd-numbered). Each Clifford is compiled as $R_z(c)\,P\,R_z(a)$ with virtual $R_z$ rotations and the fewest physical pulses $P$ (none for 4 Cliffords, one $\sqrt{X}$ for 16, one $X$ for 4), so $r = 20/24$; on IonQ the pulses are native GPI2 and GPI gates. Every check draws new sequences.

Table~\ref{tab:probes} gives the design. With ideal readout, the information per shot about a decay time $T$ peaks at $\tau = 1.59\,T$ for relaxation and $0.80\,T$ for an echo, so delays at 0.5, 1 and 1.5 times the prior bracket the echo optimum, reach close to the relaxation optimum, and leave two degrees of freedom to test the model (Appendix~\ref{app:fisher}). The shortest Ramsey delay, $\tau_{\min} = 0.1\,\prior{T_2}$, fixes $\Delta\omega$ without ambiguity for $|\Delta\omega| < \pi/\tau_{\min}$; the longer delays set its precision. At the prior gate error the RB decay falls to about $e^{-1/2}$ at $m_{\max}$, where a shot carries 90\% of the largest possible information about $\varepsilon$; this longest length, $m_{\max} = 0.3/\prior{\varepsilon} = 1/[2(1-p)]$ at the prior, is the one recommended by Harper \emph{et al.}~\cite{Harper2019}. On IBM the priors are the backend's $T_1$, $T_2$ (at most $2T_1$), $\sqrt{X}$ gate error and readout errors, and delays are rounded to the sample time; if either calibrated $T_1$ or $T_2$ is missing, Canary falls back to wide, architecture-based delays for all three probes (on superconducting qubits 0.51, 22 and 987~$\mu$s for relaxation, 5.6, 28, 140 and 400~$\mu$s for Ramsey and 28, 140 and 400~$\mu$s for the echo). Missing readout errors are replaced by $e_{01} = 0.030$ and $e_{10} = 0.008$, a gate-error prior of zero is raised to $10^{-6}$, and one outside the accepted range is replaced by $3\times10^{-4}$. The report records the source of every prior.

\begin{table}[t]
\caption{Probe circuits per qubit. $\prior{T_1}$, $\prior{T_2}$, $\prior{\varepsilon}$: the provider's calibrated values; $m_{\max} = \mathrm{round}(0.3/\prior{\varepsilon})$, limited to 16--5,000.}
\label{tab:probes}
\centering
\footnotesize
\begin{adjustbox}{max width=\linewidth}
\begin{tabular}{lcccc}
\hline
Probe & Circuits & Delays or lengths & Shots per circuit & Estimates \\
\hline
Relaxation & 3 & $(0.5,\,1,\,1.5)\,\prior{T_1}$ & 300 & $T_1$ \\
Ramsey ($x$, $y$) & $4\times 2$ & $(0.1,\,0.5,\,1,\,1.5)\,\prior{T_2}$ & 600 & $T_2^*$, $\Delta\omega$ \\
Hahn echo & 3 & $(0.5,\,1,\,1.5)\,\prior{T_2}$ & 500 & $T_2$ \\
Clifford RB & $10+20+30$ & $(\tfrac{1}{16},\,\tfrac{1}{2},\,1)\,m_{\max}$ & 24 & $\varepsilon$ \\
\hline
Total & 74 & & 8,640 shots & \\
\hline
\end{tabular}
\end{adjustbox}
\end{table}

\begin{algorithm}[t]
\caption{One Canary check}
\label{alg:canary}
\vspace{2pt}\hrule\vspace{4pt}
\footnotesize\raggedright
\begin{algorithmic}[1]
\Require backend, qubits $Q$; shots per circuit $N = 300$ (relaxation), 600 (Ramsey), 24 (RB), 500 (echo)
\For{$q \in Q$}
  \State read $\prior{T_1}$, $\prior{T_2}$, $\prior{\varepsilon}$, $e_{01}$, $e_{10}$ (else defaults)
  \State relaxation delays $(0.5, 1, 1.5)\prior{T_1}$, echo $(0.5, 1, 1.5)\prior{T_2}$
  \State Ramsey delays $(0.1, 0.5, 1, 1.5)\prior{T_2}$
  \State $m_{\max} \gets \min(5000, \max(16, \mathrm{round}(0.3/\prior{\varepsilon})))$
  \State draw 10, 20, 30 random Clifford sequences at $m_{\max}/16$, $m_{\max}/2$, $m_{\max}$, ending alternately in $|0\rangle$ and $|1\rangle$
\EndFor
\State split $Q$ into groups with no coupled pair (two-colouring of the coupling map)
\State merge circuit $k$ of every qubit in a group into one circuit; submit all circuits as one job
\For{$q \in Q$, on its own classical bit}
  \State $T_1$, $T_2$: weighted least squares, Eqs.~(\ref{eq:t1}) and (\ref{eq:echo})
  \State $\Delta\omega$: unwrapped Ramsey phases; then $T_2^*$ with $\Delta\omega$ fixed, Eq.~(\ref{eq:ramsey})
  \State $\varepsilon$: fit $D(m) = A p^m$, Eq.~(\ref{eq:rb}); $\varepsilon = (1-p)/2r$
  \State $\chi^2/\nu$ of each probe; inflate $\sigma_{T_2}$ by $\sqrt{\max(\chi^2/\nu, 1)}$
  \State status $\gets$ RED if a fit failed; YELLOW if a $\chi^2/\nu$ exceeds its limit or $|T_2^* - T_2| > 0.2\,T_2$; else GREEN
\EndFor
\State \Return report; two reports are compared with Holm-corrected $z$ tests at $\alpha = 4.55\%$
\end{algorithmic}
\vspace{4pt}\hrule
\end{algorithm}

\subsection{Inversion}
\label{sec:inversion}

Readout error enters the relaxation, Ramsey and echo models through the provider's $e_{01}$ and $e_{10}$, which are not fitted: an ideal probability $p$ of outcome 1 is observed as $\tilde p = p(1 - e_{01}) + (1 - p)\,e_{10}$, with
\begin{align}
p_{T_1}(\tau) &= e^{-\tau/T_1}, \label{eq:t1}\\
p_{x}(\tau) &= \tfrac12\left[1 - e^{-\tau/T_2^*}\cos(\Delta\omega\,\tau)\right], \nonumber\\
p_{y}(\tau) &= \tfrac12\left[1 - e^{-\tau/T_2^*}\sin(\Delta\omega\,\tau)\right], \label{eq:ramsey}\\
p_{\mathrm{echo}}(\tau) &= \tfrac12\left[1 - e^{-\tau/T_2}\right]. \label{eq:echo}
\end{align}
$T_1$ and $T_2$ are fitted by weighted least squares with binomial weights at the fitted model, refined over two passes, and uncertainties from the fit covariance; $T_2 \le 2T_1$ and $T_2^* \le \min(2T_1, 20\,\prior{T_2})$. The fits are also bounded to $T_1$ between 100~ns and 5~ms and $T_2, T_2^* \ge 100$~ns on superconducting qubits, and to $0 \le \varepsilon \le 0.5$ and $0 \le A \le 1.5$. A fit that ends at a bound keeps its covariance uncertainty, is marked as at a bound in the report, and is not counted as failed. With $|1\rangle$ the excited state, the sign of the $y$ quadrature in Eq.~(\ref{eq:ramsey}) makes $\Delta\omega$ the rate of the $z$ rotation accumulated during the delay in the frame of the drive, $\omega_{\mathrm{drive}} - \omega_{\mathrm{qubit}}$; the Ramsey frequency of \QE{}, once its imposed 100~kHz oscillation is subtracted, has the same sign.

The frequency offset comes from the Ramsey phases. After the readout offset $e_{01} - e_{10}$ is removed, the quadratures at delay $\tau_k$ give a Bloch-vector length $a_k$ (scaled by the readout contrast $1 - e_{01} - e_{10}$) and phase $\phi_k = \mathrm{atan2}(y_k, x_k)$. From the shortest delay on, each phase is unwrapped to the branch nearest the current prediction and added to a weighted fit of $\phi = \Delta\omega\,\tau$ through the origin with weights $a_k^2 N$, so that $\sigma_{\Delta\omega} = (\sum_k a_k^2 N \tau_k^2)^{-1/2}$, with the variance of each phase taken as $1/(a_k^2 N)$. A delay is used only if $a_k \geq 3/\sqrt{N}$, unwrapping stops when the branch becomes ambiguous ($\sigma_{\Delta\omega}\tau_k \geq \pi/3$), and the estimate is limited to $|\Delta\omega| \leq 0.9\pi/\tau_{\min}$ (Appendix~\ref{app:alias}). $T_2^*$ is then fitted with $\Delta\omega$ fixed.

The gate error comes from the difference between the sequences that end in $|0\rangle$ and those that end in $|1\rangle$~\cite{Muhonen2015,Fogarty2015,Harper2019,Helsen2019},
\begin{equation}
D(m) = \bar P_0^{(0)}(m) - \bar P_0^{(1)}(m) = A\,(1 - 2r\varepsilon)^{m},
\label{eq:rb}
\end{equation}
where $\bar P_0^{(e)}$ is the mean probability of outcome 0 for end state $e$. The difference removes the asymptote, so no floor is fitted, and readout error only rescales $A$, exactly for gate-independent noise (Appendix~\ref{app:rb}). This offset-free difference is the estimator of Harper \emph{et al.}~\cite{Harper2019} [their Eq.~(6)], which follows similar earlier single-qubit methods~\cite{Muhonen2015,Fogarty2015} and, with two input states, is also used in Ref.~\cite{Helsen2019}; it is not new here. $A$ and $\varepsilon$ are fitted with each $D(m)$ weighted by its standard error over the sequences. The error per Clifford is $(1-p)/2 = r\varepsilon$, so $\varepsilon$ is the mean error per physical pulse. It is an RB error rate: for gate-dependent noise the decay remains close to a single exponential, but its rate need not equal the average infidelity of the pulses~\cite{Proctor2017,Wallman2018}.

Canary reports the echo time as $T_2$ and $T_2^*$ separately, since under low-frequency noise the Ramsey decay is faster and not exponential; $\sigma_{T_2}$ is inflated by $\sqrt{\max(\chi^2/\nu, 1)}$ of the echo fit. Each $\chi^2$ uses the binomial variance at the fitted model (for RB, the variance between sequences), with $\nu = 2$ for relaxation, 6 for Ramsey (8 points, 2 parameters), 1 for RB (3 lengths, 2 parameters) and 2 for echo. A fit fails when the optimizer raises an error or returns a zero or non-finite uncertainty; it is then reported as undefined, with infinite uncertainty; if the shortest Ramsey delay shows no contrast, $\Delta\omega$ keeps its single-delay value with infinite uncertainty.

\subsection{Health status and comparison of checks}
\label{sec:health}

A qubit is RED if any fit failed, including a Ramsey probe with no contrast at its shortest delay. It is YELLOW if any $\chi^2/\nu$ exceeds the $(1 - 0.05/4)$ quantile of $\chi^2_\nu/\nu$ (4.38, 2.71 and 6.24 for $\nu = 2$, 6 and 1) or if $T_2^*$ and $T_2$ differ by more than 20\% of $T_2$, and GREEN otherwise. On data that follow the model each probe nominally exceeds its limit 1.25\% of the time, at most 5\% per qubit before the $T_2^*$ rule; Sec.~\ref{sec:res-ideal} gives the measured rates. The status describes the measurement, not the quality of the qubit. The report also advises dynamical decoupling~\cite{Viola1999,Ezzell2023} when $T_2^*/T_2 < 0.8$ and a frame update when $|\Delta\omega|\,T_2^* > 1$~rad; both thresholds are our choices. $T_2^*$ is reported and used by the health status and the decoupling advice, but is not benchmarked: under correctly specified noise it equals $T_2$, and under slow dephasing the Ramsey decay is not exponential, so the fitted exponential time depends on the delays sampled and corresponds to no unique decay time.

Two checks are compared with $z = (\theta_{\mathrm{after}} - \theta_{\mathrm{before}})/(\sigma_{\mathrm{before}}^2 + \sigma_{\mathrm{after}}^2)^{1/2}$ per parameter, each $\sigma$ inflated by $\sqrt{\max(\chi^2/\nu, 1)}$ of its fit. The four two-sided $p$ values of a qubit, for $T_1$, $T_2$, $\Delta\omega$ and $\varepsilon$ ($T_2^*$ is not compared, and a parameter without a defined $z$ leaves the family), are corrected with Holm's step-down procedure~\cite{Holm1979} at the family-wise level $\alpha = 2[1 - \Phi(2)] = 4.55\%$; a qubit RED in the later check is also flagged. When $n$ checks are compared with one baseline, each comparison runs the same Holm test at family-wise level $\alpha/n$.

\subsection{Execution}
\label{sec:execution}

On IBM the qubits are split into groups with no coupled pair by two-colouring the coupling map (a set of qubits whose couplings are not bipartite is grouped greedily and can need more than two groups), and circuit $k$ of every qubit in a group is merged into one circuit, each qubit with its own classical bit. All circuits are transpiled on a fixed layout without optimization and run in one job of IBM's Sampler primitive with its default options; no twirling or dynamical decoupling is requested. Because the client-side \texttt{Sampler} class of qiskit-ibm-runtime 0.50.0 accepts a single shot count per job, each circuit carries an inert $R_z(0)$ and runs as several 4-shot executions that add up to its shots. The qubits of a merged circuit have different delays and sequence lengths, and the package does not schedule the circuit: when each probe starts relative to the common readout is left to IBM's compiler. The models use the nominal delays. This is correct if a shorter probe is placed so that it ends at the readout, with the qubit waiting in $|0\rangle$ beforehand, and biased if the qubit instead waits between its probe and the readout. The data favour the first case: in C1--C3 the 63 qubits whose prior $T_1$ was below 60\% of the longest in their group returned a median $T_1$ of 1.08--1.15 times their prior, whereas waiting before the readout would have lowered it to about 0.6 times or less. The shots executed scale with the number of groups, not of qubits: the 154 qubits of \kingston{} formed groups of 91 and 63.

On IonQ devices, the native gates on Forte-1 are GPi, GPi2 and ZZ~\cite{IonQGates}. The documented native gate set has no delay instruction, which the relaxation, Ramsey and echo probes require, so Canary was limited to estimating only gate error there. With seconds-long coherence times~\cite{IonQForte}, those probes would take nearly twelve hours per check (Table~\ref{tab:nisq}). The ions share circuits, each with its own sequences (simultaneous RB~\cite{Gambetta2012}), so $\varepsilon$ includes crosstalk from driving all ions; the execution times indicate that the pulses on different ions were not applied at the same time, so it also includes error accumulated while an ion waits (Sec.~\ref{sec:ionq}). Circuits are sent in IonQ's native gates with debiasing off, in jobs of at most 150,000 gates holding the same mix of lengths. The prior is one minus the single-qubit fidelity in IonQ's published characterization (its median, where given).

\subsection{Simulations}
\label{sec:sim}

The simulations use the package's single-qubit simulator, built on Qiskit~\cite{JavadiAbhari2024} and its Aer backend: relaxation, depolarizing gate error and readout error are Aer noise channels, and detuning phases and drive-amplitude errors explicit unitaries. Each simulated qubit is an independent device whose $T_1$, pure-dephasing time $T_\phi$ and $\varepsilon$ are drawn log-uniformly (Table~\ref{tab:sim}), with $T_2 = [1/(2T_1) + 1/T_\phi]^{-1} \le 2T_1$; every pulse is followed by relaxation over its duration and depolarizing error that shrinks the Bloch vector by $1 - 2\varepsilon$. The superconducting population overlaps the representative Heron $T_1$ band quoted in Ref.~\cite{SharmaLau2026} but has weaker coherence ($T_2 \le 160~\mu$s, median about 70~$\mu$s).

\begin{table*}[t]
\caption{Simulated qubits. Values are drawn per qubit (log-uniform for ranges unless noted). ``Ideal'': the regime whose noise follows Canary's model; ``NISQ'': mechanisms added outside that model, each acting on every qubit of the platform shown. The last column gives the measurement each value is anchored to; where a value is chosen rather than measured, this is stated.}
\label{tab:sim}
\centering
\footnotesize
\begin{adjustbox}{max width=\linewidth}
\begin{tabular}{p{0.15\textwidth}p{0.21\textwidth}p{0.16\textwidth}p{0.38\textwidth}}
\hline
Quantity & Superconducting & Trapped ion & Basis \\
\hline
$T_1$ & 80--400 $\mu$s & 10--200 s & Chosen; representative Heron band 100--300 $\mu$s quoted in Ref.~\cite{SharmaLau2026}; vendor 10--100 s~\cite{IonQForte}, widened \\
Pure dephasing $T_\phi$ & 40--200 $\mu$s & 0.1--3 s & Chosen; extends below Heron coherence; vendor $T_2 \sim 1$ s~\cite{IonQForte}, far below a laboratory estimate with dynamical decoupling~\cite{Wang2021} \\
$\varepsilon$ & $10^{-4}$--$2\times10^{-3}$ & $10^{-4}$--$2\times10^{-3}$ & Chosen; includes the Forte median~\cite{Chen2024} and, with $\varepsilon = (1-p)/2$ from the reported RB decay base $p$, the best two qubits of an earlier IonQ system~\cite{Wright2019} \\
Readout $e_{01}$, $e_{10}$ & 0.030, 0.008 & 0.0059, 0.0041 & Chosen, mean 1.9\%, within the 1.25--2.41\% listed for three Heron backends~\cite{SharmaLau2026}; SPAM 0.5\%~\cite{Chen2024} taken as the mean, split $1.45{:}1$ as in the hyperfine (unshelved) detection of Ref.~\cite{Mai2024} \\
Gate duration & 50 ns & 110 $\mu$s & Order of magnitude; SK1 gate time~\cite{Chen2024} \\
\hline
\multicolumn{4}{p{0.96\textwidth}}{Ideal regime: stationary Markovian noise, readout known exactly, $|\Delta\omega|$ uniform between 0.2 and 1 times a ceiling of at most a fifth of Canary's range limit, prior uniform within $\pm10\%$ (SC) or $\pm5\%$ (TI) of the truth} \\
\hline
NISQ: $T_1$ drift & OU on $\ln T_1$, s.d. 0.22, 30 min & -- & $T_1$ s.d. about 20\% of mean~\cite{Burnett2019}; time chosen, as jumps occur on minutes to hours~\cite{Klimov2018} \\
NISQ: $T_1$ switching & two levels 12\% apart; Lorentzian rate $71\,\mu$Hz--$1.9$ mHz & -- & Rates~\cite{Burnett2019}; size chosen, our estimate from the noise amplitudes tabulated there, which also show larger switches \\
NISQ: frequency drift & $1/f^{0.57}$, s.d. $2\pi\times2$ kHz & OU, s.d. 0.23 Hz, 637 s & $\alpha$ from flux noise in a tunable transmon~\cite{Slichter2012}, chosen although exponents near 1 are also reported~\cite{Randeria2024}; excursions $<15$ kHz on one qubit, $<100$ kHz on the others measured~\cite{Dhieb2025}, s.d. chosen; correlation time $1/(2\pi f)$ from the upper edge $f$ of the drift band of a laboratory surface-trap ion~\cite{Proctor2020}, s.d. bounded by $T_2$ \\
NISQ: quasi-static dephasing & $T_2^*/T_2 \in [0.37, 0.91]$, median 0.72 & -- & Ten measured Ramsey/echo ratios on eight two-dimensional transmons~\cite{Place2021}; a three-dimensional device in its preprint (0.14) is left out \\
NISQ: frequency offset & uniform, $|\Delta\omega/2\pi| \le 15$ kHz & uniform, $\le 0.5$ Hz & Chosen from measured excursions~\cite{Dhieb2025,Proctor2020}; independent of Canary's range \\
NISQ: coherent amplitude error & share of $\varepsilon$ uniform in $[0, 0.3]$ & same & Chosen; calibration-based IBM models have no coherent term~\cite{Bautra2026} \\
NISQ: detuning during pulses & $\Delta\omega$ acts while a pulse plays & same & No new parameter \\
NISQ: motional heating & -- & $+1.3\times10^{-6}$ per gate & Reference rate 13 phonons/s of a $^{40}$Ca$^{+}$ ion in a room-temperature Paul trap~\cite{Teller2021} times a chosen coefficient of $10^{-7}$ \\
NISQ: readout heterogeneity & each error times a log-uniform factor in $[0.5, 1.5]$ & same & Chosen \\
NISQ: stale prior & 1 h old; $\times\,U(1 \pm f)$, $f \sim U(0, 0.5)$ & same & Chosen; applies to $T_1$, $T_2$, readout and the simulated $\sqrt{X}$ error used as the $\varepsilon$ prior \\
NISQ: drift during the check & none: drift is updated every 27 s or more and a check lasts 0.2--3 s (up to 22 s in the shot sweep) & drift updated every 32 s over a check of hours; Canary in 10 interleaved blocks & No repetition delay (a lower bound on duration) \\
\hline
\end{tabular}
\end{adjustbox}
\end{table*}

The NISQ regime adds the mechanisms of Table~\ref{tab:sim}; quasi-static dephasing is a static frequency shift per shot, which the echo refocuses and which is not applied in RB sequences, and the coherent error plays each pulse $G(\theta)$ as $G(\theta(1 + f))$. The simulator's coherent crosstalk~\cite{Rudinger2021,Mueller2025} needs two qubits and does not act here, and $T_\phi$ and $\varepsilon$ do not drift. We simulated 500 qubits per platform and regime, the NISQ ones on seeds not used during development; the first 200 also ran a shot sweep from 1,080 to 138,240 in doublings. Each estimate is scored against the parameter averaged over the shots of the circuits that measure it during that tool's run, and $\varepsilon$ against the exact RB decay of the 24 compiled Cliffords under the simulated pulse channel, per pulse. Each simulated drift process is updated on its own time grid: every 90~s for superconducting $T_1$ and frequency drift, every 27~s or more for $T_1$ switching and every 32~s for trapped-ion frequency drift. A superconducting check lasts at most 3~s at the default budgets and 22~s in the shot sweep, and every superconducting parameter had the same truth in every arm, so none changed while a check ran; only the trapped-ion checks, which last hours, drift while they run. Every model parameter's value and source is recorded in the package~\cite{Canaryrepo}.

\subsection{Comparator}
\label{sec:comparator}

\QE{} (version 0.14.2) ran on the same simulated qubits from the same simulated time. Its standard configuration follows IBM's tutorial~\cite{IBMtutorial}: $T_1$ and one-echo Hahn experiments at delays of 1, 20, 40, 80, 200 and 400~$\mu$s and RB at lengths 10, 100 and 500 with 10 sequences each, at 1,000 shots per circuit, plus the documentation's Ramsey example~\cite{QEdocs}, 25 delays from 1 to 49~$\mu$s with a 100~kHz oscillation at 2,000 shots: 92,000 shots per qubit, 10.6 times Canary's. For trapped ions the delays were rescaled by the priors; the RB lengths were not. \QE{} with equal shots keeps this design with Canary's shots per parameter (900, 1,500, 4,800 and 1,440). All analyses were \QE{}'s defaults, which leave the decay floors of RB, $T_1$ and the Hahn echo free~\cite{QEdocs}; $\varepsilon$ is compared with \QE{}'s error per $\sqrt{X}$ gate, which \QE{} obtains from its error per Clifford with a pulse count per Clifford that matches Canary's $r$ to within 2\% on average.

This comparator is a fixed design. Unlike Canary, it does not adapt its delays or RB lengths to the priors, so the comparison is between Canary and \QE{} as configured in IBM's tutorial, not between the two estimators under equally adapted designs. IBM has since retired the tutorial page and merged it into Ref.~\cite{IBMrefresh}; Ref.~\cite{IBMtutorial} links the version used.

\subsection{Hardware runs}
\label{sec:ibm}

On \kingston{} we ran, in about one hour, Canary (C1), \QE{} in the standard configuration (\QE{}1), Canary (C2), \QE{} (\QE{}2) and Canary (C3), each started when the previous one finished, on the 154 qubits that IBM reported operational with a complete calibration. Canary's priors were read again before each step; \QE{} ran each experiment type as one job, in parallel within each of Canary's two groups. We re-ran \QE{}'s $T_1$ and RB analyses on its raw counts with the defaults, which reproduced every saved value, and with the decay floor fixed: the RB asymptote at 1/2, its value for symmetric readout and unital noise, and the $T_1$ offset at IBM's $P(1|0)$. \QE{}'s Hahn-echo analysis also has a free baseline, which we did not refit. \QE{}1 and \QE{}2 used the same RB sequences (a fixed seed per qubit), whereas every Canary check draws new ones.

On IonQ Forte-1 we fixed in advance ten ions with no two neighbours (0, 3, 6, 9, 12, 14, 18, 21, 27 and 33) and submitted four runs (A--D) together, each with its own sequences. All four runs took about 36 minutes per run, since all ions were characterized in parallel. They were executed one after another over about 14~h for reasons IonQ did not report, likely calibration and queue. The published prior, $2.0\times10^{-4}$, gives lengths of 94, 750 and 1,500. Each run is 60 circuits of 24 shots with all ten ions in every circuit.

\subsection{Statistics}
\label{sec:stats}

Medians are given with exact 95\% confidence intervals from order statistics, and proportions with Clopper--Pearson intervals~\cite{Clopper1934}. Paired comparisons use two-sided sign tests, Holm-corrected~\cite{Holm1979} within each family (the tests of one figure or table). Agreement on hardware uses Bland--Altman bias and 95\% limits of agreement with their confidence intervals~\cite{Bland1986}. Change across Canary's three checks is tested by referring Cochran's heterogeneity statistic $Q$~\cite{Cochran1954} to a $\chi^2$ distribution, and its size beyond the error bars is the method-of-moments between-check standard deviation $\tau$~\cite{DerSimonian1986}. Rank correlations are Spearman's $\rho$~\cite{Spearman1904}, with intervals from Fisher's $z$ transform with the standard error $\sqrt{1.06/(n-3)}$ of Fieller \emph{et al.}~\cite{Fieller1957}, given there for $10\le n\le 50$ and $\rho\le 0.8$, and overlaps of alarms are tested with a one-sided Fisher's exact test. The confidence intervals of Fig.~\ref{fig:kingston}e are bootstrap intervals~\cite{Efron1979}.

\section{Results}
\label{sec:results}

\subsection{Correctly specified noise}
\label{sec:res-ideal}

\begin{figure}[t]
\centering
\includegraphics[width=\columnwidth]{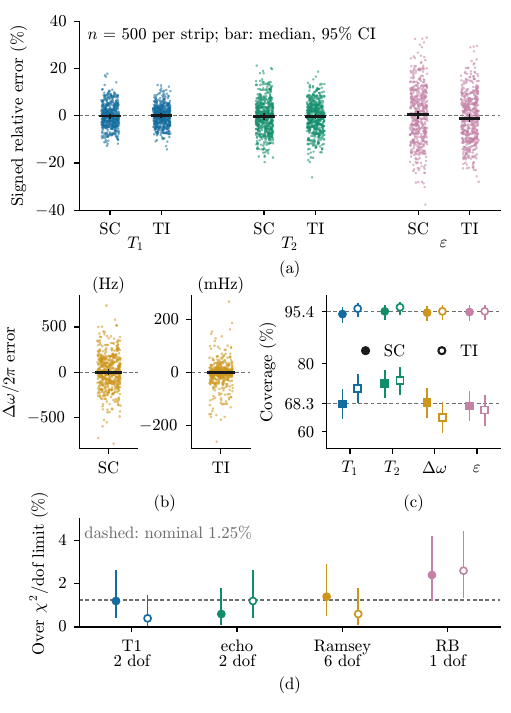}
\caption{Correctly specified noise: 500 simulated qubits per platform. (a) Signed relative error of $T_1$, $T_2$ and $\varepsilon$; bars, median and its 95\% confidence interval. (b) Signed error of $\Delta\omega/2\pi$. (c) Share of qubits with $|z| \leq 2$ (circles) and $|z| \leq 1$ (squares), $z = (\text{estimate} - \text{truth})/\sigma$; filled, SC; open, TI; error bars, Clopper--Pearson 95\% intervals; dashed, the nominal 95.4\% and 68.3\%. (d) Share of qubits whose $\chi^2/\nu$ exceeds the probe's limit; dashed, the nominal 1.25\%.}
\label{fig:ideal}
\end{figure}

With noise that follows Canary's model (Fig.~\ref{fig:ideal}), all 4,000 fits converged and every median signed error was consistent with zero. Median absolute errors were 2.9--3.1\% ($T_1$), 4.3--4.8\% ($T_2$), 7.4--8.1\% ($\varepsilon$), and 122~Hz (SC) and 12~mHz (TI) for $\Delta\omega/2\pi$. The error bars were calibrated: 94.6--96.6\% of qubits fell within $2\sigma$ of the truth and 64.2--75.0\% within $1\sigma$ (nominal 95.4\% and 68.3\%). The $\chi^2$ limits flagged 0.4--1.4\% of relaxation, echo and Ramsey fits (nominal 1.25\%) but 2.4\% (SC) and 2.6\% (TI) of RB fits, whose weights come from only 5 to 15 sequences per end state. In all, 9.2\% (SC) and 8.8\% (TI) of qubits were YELLOW, 3.8\% and 4.0\% through the $T_2^*/T_2$ rule, which estimation noise alone can trigger. Canary's reported $\sigma$ equals the Cram\'er--Rao bound of its design, and its errors reach that bound (Appendix~\ref{app:crb}).

\subsection{Accuracy and calibration under realistic noise}
\label{sec:res-nisq}

\begin{figure*}[t]
\centering
\includegraphics[width=\textwidth]{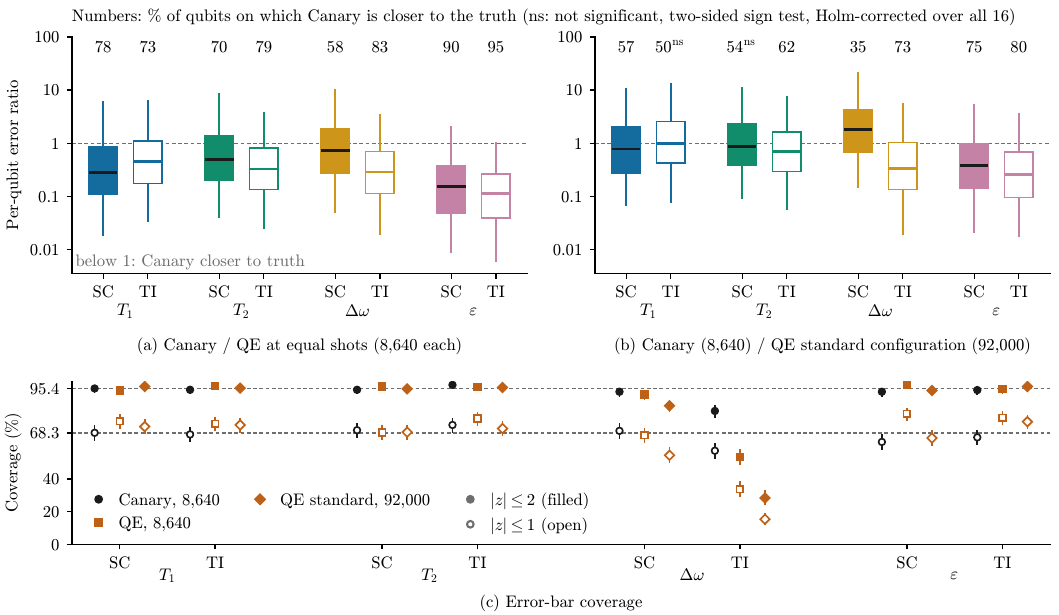}
\caption{Realistic noise: 500 simulated qubits per platform with mechanisms outside Canary's model (Table~\ref{tab:sim}). (a) Per-qubit ratio of Canary's absolute error to that of \QE{} with the same 8,640 shots; (b) the same against \QE{} in the standard configuration (92,000 shots). Boxes, quartiles; whiskers, 5th to 95th percentiles; numbers, percentage of qubits on which Canary is closer to the truth (two-sided sign test, Holm-corrected over all 16 comparisons; ns, not significant). (c) Error-bar coverage of the three methods ($|z| \leq 2$ filled, $|z| \leq 1$ open; bars, 95\% intervals). Failed \QE{} fits are excluded (Table~\ref{tab:nisq}).}
\label{fig:nisq}
\end{figure*}

With mechanisms outside its model, Canary was closer to the truth than \QE{} with equal shots on 58--95\% of qubits for every parameter and platform (Fig.~\ref{fig:nisq}a; all significant after Holm correction; median per-qubit error ratios 0.11--0.74). Against \QE{} in the standard configuration, with 10.6 times more shots (Fig.~\ref{fig:nisq}b), Canary was closer for $\varepsilon$ (on 75\% and 80\% of SC and TI qubits; median error ratios 0.38 and 0.26), TI $\Delta\omega$ (73\%), TI $T_2$ (62\%) and SC $T_1$ (57\%). The two were indistinguishable for SC $T_2$ (54\%) and TI $T_1$ (50\%). \QE{} was closer for SC $\Delta\omega$ (Canary closer on 35\%; median ratio 1.8), where its Ramsey experiment spends 50,000 shots on 25 delays against Canary's 4,800 on four. Table~\ref{tab:nisq} lists the median errors. These comparisons are against IBM's fixed tutorial design (Sec.~\ref{sec:comparator}). Canary's advantage for $\varepsilon$ comes largely from RB lengths set by the prior, against lengths of 10, 100 and 500 that suit only part of the simulated range of $\varepsilon$, so it is a property of the design and not of the estimator alone; we did not simulate \QE{} with lengths adapted to the prior.

Canary's $2\sigma$ coverage in its first check (91.6--96.0\% in the repeat) was 93.6--97.8\% for every parameter except TI $\Delta\omega$ (81.8\%, standard deviation of $z$ 2.1; Fig.~\ref{fig:nisq}c, Table~\ref{tab:s1}), whose frequency drifts during a check lasting hours (Table~\ref{tab:nisq}). \QE{}'s standard $\Delta\omega$ coverage was 85.0\% (SC) and 28.3\% (TI). Canary returned every estimate; \QE{} failed on up to 35 of 2,000 (Table~\ref{tab:nisq}). Two Canary checks of the same qubit from the same simulated time, differing only in sequences and shot noise, reported a change on 2.8\% [1.5, 4.7] (SC) and 4.2\% [2.6, 6.3] (TI) of qubits, within the 4.55\% level (Table~\ref{tab:s2}). In this regime 84.2\% (SC) and 48.0\% (TI) of qubits were YELLOW (Table~\ref{tab:s4}), mostly flagging real departures from the model: the Ramsey fit exceeded its limit on about a quarter, where an exponential does not describe slow dephasing (SC) or drift during the check (TI), and 93.4\% of SC qubits had a true $T_2^*/T_2$ below 0.8.

\begin{table*}[!t]
\centering
\footnotesize
\caption{Median absolute error [95\% CI] against the simulator's truth, 500 simulated qubits per platform (relative error for $T_1$, $T_2$, $\varepsilon$; absolute error of $\Delta\omega/2\pi$). Circuit time: median delays plus gate time per check, a lower bound (no repetition delay or readout). Failed fits: estimates QE did not return, excluded from the medians.}
\label{tab:nisq}
\begin{adjustbox}{max width=\linewidth}
\begin{tabular}{llrrccccr}
\hline
Platform & Method & Shots & Circuit time (s) & $T_1$ (\%) & $T_2$ (\%) & $\Delta\omega/2\pi$ (Hz) & $\varepsilon$ (\%) & Failed fits \\
\hline
SC & Canary & 8,640 & 0.557 & 3.13 [2.81, 3.37] & 5.33 [4.76, 5.74] & 190 [159, 213] & 7.95 [6.85, 9.05] & 0/2000 \\
SC & QE, equal shots & 8,640 & 0.430 & 9.90 [8.56, 11.8] & 10.3 [9.38, 11.4] & 264 [230, 297] & 53.4 [50.8, 55.6] & 3/2000 \\
SC & QE standard & 92,000 & 2.99 & 3.84 [3.38, 4.41] & 5.02 [4.67, 5.55] & 110 [93.5, 123] & 18.7 [17.0, 20.8] & 0/2000 \\
\hline
TI & Canary & 8,640 & 42,700 & 2.94 [2.65, 3.30] & 5.20 [4.56, 5.75] & 0.0313 [0.0268, 0.0340] & 7.40 [6.68, 7.95] & 0/2000 \\
TI & QE, equal shots & 8,640 & 37,200 & 6.61 [6.03, 7.46] & 14.2 [12.9, 15.8] & 0.114 [0.103, 0.125] & 54.6 [53.2, 57.0] & 35/2000 \\
TI & QE standard & 92,000 & 251,000 & 2.82 [2.64, 3.03] & 6.85 [6.05, 7.53] & 0.0806 [0.0692, 0.0934] & 29.6 [24.9, 33.8] & 6/2000 \\
\hline
\end{tabular}
\end{adjustbox}
\end{table*}

\subsection{Shot budget and robustness}
\label{sec:res-budget}

\begin{figure*}[t]
\centering
\includegraphics[width=\textwidth]{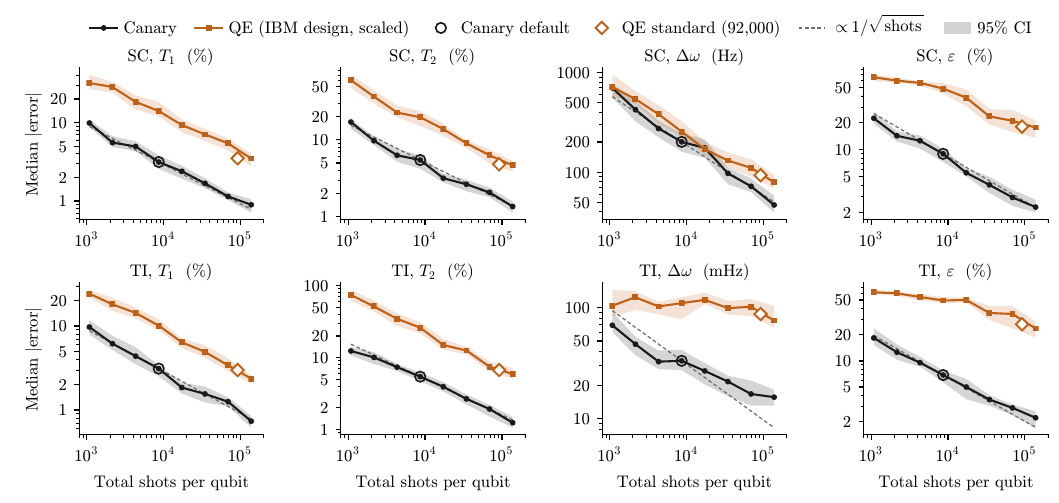}
\caption{Accuracy against shot budget on the 200 simulated qubits per platform of the sweep: median absolute error with its 95\% confidence interval against the total shots per qubit, for Canary with every circuit's shots scaled and for \QE{} with the standard design scaled to the same budgets. Circles, Canary's default (8,640 shots); diamonds, \QE{} in the standard configuration (92,000 shots); dashed, $\propto 1/\sqrt{N}$ through Canary's default. $T_1$, $T_2$ and $\varepsilon$ in percent; $\Delta\omega/2\pi$ in Hz (SC) and mHz (TI). Failed \QE{} fits are excluded (Table~\ref{tab:s5}).}
\label{fig:budget}
\end{figure*}

Canary's median errors fell as $1/\sqrt{N}$ with the total shots $N$ from 1,080 to 138,240 for $T_1$, $T_2$, $\varepsilon$ and SC $\Delta\omega$ (Fig.~\ref{fig:budget}). TI $\Delta\omega$ fell much more slowly above about $4\times10^{3}$ shots, reaching 16~mHz at the largest budget against 8~mHz expected from $1/\sqrt{N}$, consistent with a floor set by drift during the check. \QE{} with the standard design scaled to the same budgets had larger median errors at almost every budget; the confidence intervals were clearly separated for every parameter except SC $\Delta\omega$, where they overlapped at most budgets, and TI $\Delta\omega$ at the smallest budget. \QE{} also failed more often at small budgets (Table~\ref{tab:s5}).

Of 80 Spearman tests of the six conditions that differ between qubits against every parameter, tool and platform (Appendix~\ref{app:supp-sim}, Fig.~\ref{fig:robust}, Table~\ref{tab:s6}), three were significant after Holm correction. Slow dephasing degraded SC $\Delta\omega$ for both tools: from the best to the worst fifth of $T_2^*/T_2$, Canary's median error rose from 148 to 590~Hz and its $2\sigma$ coverage fell from 96\% to 87\%, while \QE{}'s rose from 67 to 368~Hz and fell from 97\% to 55\%. \QE{}'s TI $\varepsilon$ error grew with the coherent share of the gate error. None of Canary's other 39 tests was significant.

\subsection{Agreement and cost on IBM hardware}
\label{sec:res-ibm}

\begin{figure*}[t]
\centering
\includegraphics[width=\textwidth]{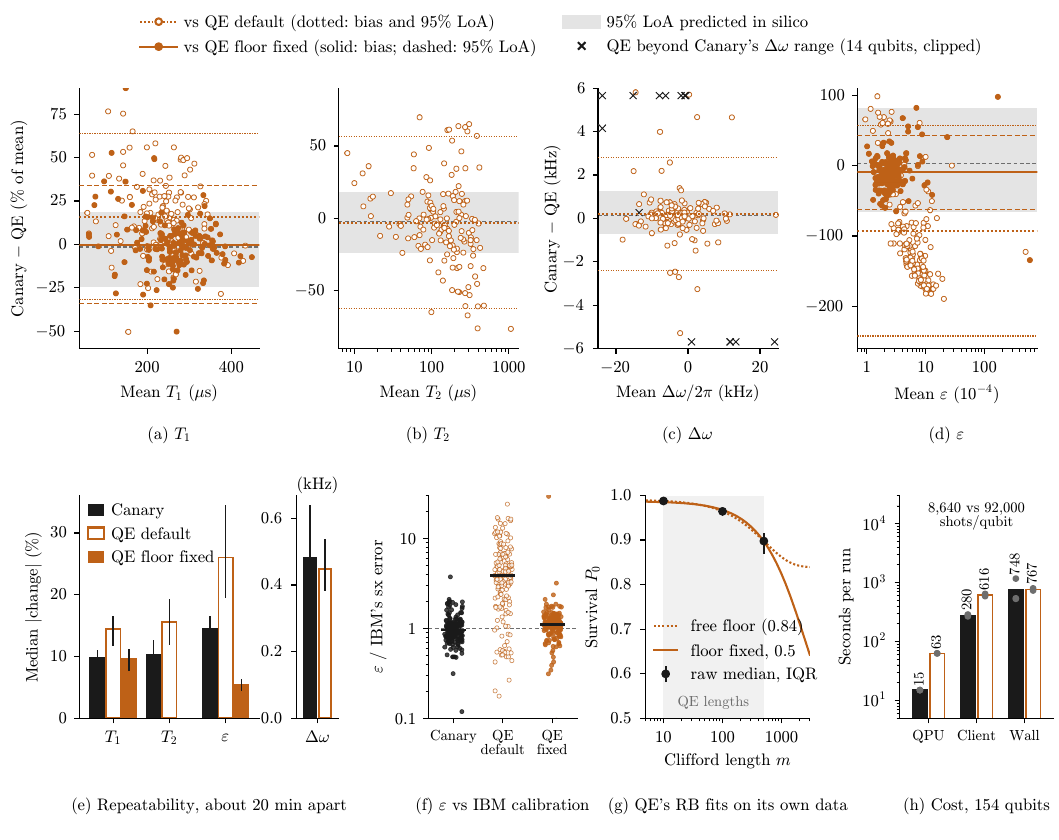}
\caption{IBM \kingston, all 154 operational qubits: Canary against \QE{} in the standard configuration. (a)--(d) Bland--Altman plots: per qubit, Canary (mean of C1 and C2) minus \QE{}1 against their mean, relative to the pair mean ($\Delta\omega$ in kHz). Open circles and dotted lines, \QE{}'s default analysis (bias and 95\% limits of agreement); filled circles, solid and dashed lines, \QE{}'s own analysis re-run with the decay floor fixed (RB asymptote at 1/2, $T_1$ offset at IBM's $P(1|0)$; $T_1$ and $\varepsilon$ only); grey band, the 95\% limits predicted from the simulation; crosses, qubits whose \QE{} offset lies beyond Canary's range, drawn at the edge and excluded. (e) Median absolute change between repeats about 20 min apart (C1 to C2, \QE{}1 to \QE{}2), with bootstrap 95\% confidence intervals. (f) $\varepsilon$ relative to IBM's published $\sqrt{X}$ gate error; bars, medians; ``QE fixed'', floor fixed. (g) \QE{}'s raw RB data (median and interquartile range over qubits of the survival at its three lengths) with its free-floor fit (asymptote 0.84) and the fit with the floor fixed at 1/2. (h) QPU time (IBM's measured usage), client time (wall-clock minus IBM-side time) and wall-clock time per run; bars and numbers, means over the runs; dots, individual runs.}
\label{fig:kingston}
\end{figure*}

Against \QE{}'s default analysis (Fig.~\ref{fig:kingston}a--d, Table~\ref{tab:h1}), Canary agreed for $T_2$ (mean difference $-3.0\%$ [$-7.8$, 1.8] of the pair mean) and, within its range, for $\Delta\omega$ (210~Hz [$-16$, 437], $n = 135$), but its $T_1$ was 16.0\% [12.1, 19.8] higher and its $\varepsilon$ differed by $-92\%$: the median per-qubit ratio to IBM's calibrated gate error (from RB that assumes identity delays err like pulses~\cite{IBMqpuinfo}) was 3.9 for \QE{} and 0.96 for Canary (Fig.~\ref{fig:kingston}f, Table~\ref{tab:h4}). Both discrepancies come from \QE{}'s free decay floor. With three parameters at three lengths the default RB fit has no degrees of freedom (Appendix~\ref{app:qe}), and the survival had decayed only to about 0.9 at 500 Cliffords (Fig.~\ref{fig:kingston}g), so the floor is poorly constrained and sampling noise is amplified about sevenfold. Further analysis is provided in Appendices~\ref{app:rb} and~\ref{app:qe}. With the floor fixed, \QE{}'s analysis of its own counts removed the $T_1$ difference ($-0.1\%$ [$-2.9$, 2.6]) and most of the $\varepsilon$ difference, leaving $-9.7\%$ [$-14.0$, $-5.4$] and $-14.3\%$ [$-18.2$, $-10.3$] in the two comparisons, a residual we have not explained; \QE{}'s floor-fixed median ratio to IBM's value was 1.10. IBM's values were measured about 12~h before the run and are therefore not free of drift.

The 95\% limits of agreement were wider than predicted from the simulation for $T_1$, $T_2$ and $\Delta\omega$, and within the prediction for $\varepsilon$ once \QE{}'s floor was fixed (Table~\ref{tab:h1}); the tools measured at different moments, and the qubits drifted. Each method's variation between repeats explains the disagreement for $T_1$ (predicted standard deviation 12.3\%, observed 11.3\%) and $\Delta\omega$ (611 and 527~Hz) but not for $T_2$ (16.6\% and 23.4\%) or $\varepsilon$ (11.4\% and 18.9\%), where part is systematic (Table~\ref{tab:h2}). Between repeats about 20~min apart, Canary changed by a median of 9.9\% ($T_1$), 10.2\% ($T_2$), 14.5\% ($\varepsilon$) and 481~Hz, against 9.6\%, 15.6\%, 5.5\% and 448~Hz for \QE{} with its floor fixed where applicable (Fig.~\ref{fig:kingston}e, Table~\ref{tab:h2}); \QE{}'s two runs reused the same RB sequences, so its 5.5\% leaves out the variance between sequences that Canary's 14.5\% includes. For $\varepsilon$, which barely drifted, 92.9\% and 90.2\% of Canary's consecutive differences lay within their combined $2\sigma$, close to the nominal 95.4\%; for $T_1$ and $\Delta\omega$ only 70.8\% and 42.2\% did (62.3\% and 31.2\% between C2 and C3; Table~\ref{tab:h3}), which drift between the checks, error bars that are too small, or both would produce.

Fits over their $\chi^2$ limit agreed less well with \QE{} (median absolute difference 15.6\% against 7.1\% for $T_1$, 28.8\% against 15.4\% for $T_2$, 715 against 286~Hz for $\Delta\omega$; Table~\ref{tab:h3}), and relaxation and echo fits exceeded their limits more often than in simulation (11--14\% and 3--8\% of qubits against 1.8\% and 1.2\%), which we have not explained. In C1, 54 qubits were GREEN, 99 YELLOW and one RED; 78 YELLOW qubits had $T_2^*$ and $T_2$ more than 20\% apart (41 for that reason alone) and 58 had a fit over its limit, most often Ramsey (Table~\ref{tab:h9}). The frame-update advice was given for 123--128 of the 154 qubits and the decoupling advice for 75--80 in the three checks, so at these thresholds neither separates qubits. A Canary check of all 154 qubits was one job of 15.0~s of QPU time; \QE{} needed four jobs and 63.0~s (Fig.~\ref{fig:kingston}h, Table~\ref{tab:h6}). Wall-clock time did not follow the QPU time: the Canary checks took 531, 542 and 1,171~s (the last with 237~s in the queue) and the \QE{} runs 735 and 799~s, most of it client-side processing and IBM-side overhead. Per circuit execution Canary used more QPU time than \QE{} (0.87 against 0.34~ms), in part because a merged circuit lasts as long as the longest probe in its group.

The clearest systematic failure is Canary's finite $\Delta\omega$ range, $|\Delta\omega/2\pi| < 0.45/\tau_{\min}$, a median of 28~kHz over the qubits (6.9 to 295~kHz; Table~\ref{tab:h5}). On 14 of 149 qubits \QE{} placed the offset beyond it; Canary's estimate then aliased or stopped at the limit and differed from \QE{} by more than 3~kHz on 13 (median 32.8~kHz, against 312~Hz within the range). 6 of the 42 reports on these qubits were GREEN, five with offsets wrong by 21 to 47~kHz: with delays close to integer multiples of $\tau_{\min}$, an offset shifted by a multiple of $1/\tau_{\min}$ fits the data equally well (Appendix~\ref{app:alias}).

\subsection{Drift on IBM hardware}
\label{sec:res-drift}

Over the hour, Canary's three checks differed beyond their error bars ($Q$ test on the uncertainties of its drift test, Holm-corrected over every qubit and parameter) for $T_1$ on 24 of 154 qubits, $T_2$ on 14 of 153, $\Delta\omega$ on 68 of the 133 inside its range, and $\varepsilon$ on 3 of 153 (Fig.~\ref{fig:drift}a, Table~\ref{tab:h7}). Each qubit's change correlated with the change \QE{} measured over the same interval, with Canary interpolated to \QE{}'s job times, for $T_1$ ($\rho = 0.26$ [0.10, 0.40]), $T_2$ (0.26 [0.10, 0.41]) and $\Delta\omega$ (0.50 [0.36, 0.62]; Holm-corrected $p = 3.4\times10^{-3}$, $3.4\times10^{-3}$ and $3.0\times10^{-9}$), but not demonstrably for $\varepsilon$ (0.14 [$-0.02$, 0.30], $p = 0.08$), which barely changed (Fig.~\ref{fig:drift}b). Independent noise in two tools cannot correlate; a shared change can. The agreement is in direction more than in size: normalized by their combined uncertainty, the differences between the tools' changes had robust standard deviations near 1 for $T_2$ and $\varepsilon$ (1.08 and 0.90) but about 2 for $T_1$ and $\Delta\omega$ (2.06 and 2.33), so for these either an error bar is too small or the parameter moved between the tools' measurements. \QE{} also flagged 7 of Canary's 8 $T_1$ alarms, 4 of 5 for $T_2$ and 25 of 38 for $\Delta\omega$ (chance rates 25\%, 5\% and 41\%), in the same direction in 36 of 38 joint cases (Table~\ref{tab:h8}); with its larger uncertainty, Canary raised fewer alarms (8 against 39 for $T_1$). Over the four parameters \QE{} also flagged 38 of Canary's 53 alarms. This overlap is not a validation of each alarm: \QE{} is not a ground truth and itself flagged 25\% and 41\% of all qubits for $T_1$ and $\Delta\omega$, and for these two parameters Canary's test is not calibrated on hardware, since its consecutive differences lay within $2\sigma$ far less often than the nominal 95.4\% (Table~\ref{tab:h3}).

\subsection{IonQ trapped-ion hardware}
\label{sec:ionq}

\begin{figure}[t]
\centering
\includegraphics[width=\columnwidth]{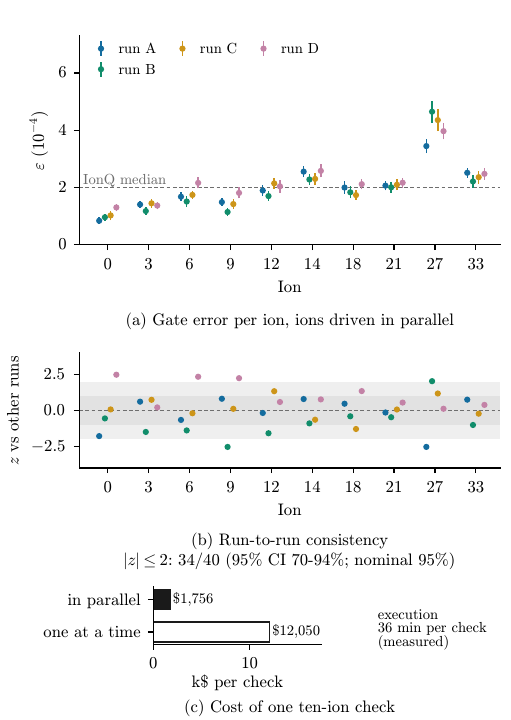}
\caption{IonQ Forte-1: gate error $\varepsilon$ of ten ions in shared circuits, in four runs with independent random sequences. (a) $\varepsilon$ per ion and run, with $1\sigma$ error bars; dashed, IonQ's published median, used as the prior. (b) Run-to-run consistency: each run against the weighted mean of the other runs of the same ion, in units of their combined uncertainty; shaded, $|z| \leq 1$ and $|z| \leq 2$. (c) Cost of one ten-ion check with the ions in shared circuits and with one ion at a time, from IonQ's estimate and the rate card of our account (0.000128~USD per single-qubit gate and shot, at least 20.08~USD per circuit); execution time summed over the jobs of each run.}
\label{fig:ionq}
\end{figure}

On IonQ Forte-1 (Fig.~\ref{fig:ionq}) the median $\varepsilon$ over the ten ions was $1.95$, $1.77$, $1.92$ and $2.14\times10^{-4}$ in runs A--D, against IonQ's published $2.0\times10^{-4}$, listed as a 0.02\% single-qubit error from Clifford RB~\cite{IonQForte}. The protocols differ, so this is a consistency check rather than a calibration. The ions differed far more: their means over runs ranged from $1.03\times10^{-4}$ (ion 0, lowest in every run) to $4.11\times10^{-4}$ (ion 27, highest in every run), and the rank order repeated between runs (pairwise Spearman $\rho$ 0.90--0.99). No ion was measured alone in runs A--D and the four runs belong to one session. The difference between ions therefore repeats within a session, but we have not established whether it is a gate error of the ion or an effect of its position in the chain or of waiting, nor whether it persists. The runs scattered more than their error bars allow: against the weighted mean of the other three runs, 34 of 40 values lay within $|z| \le 2$ (85\%, 95\% CI 70--94\%), whereas the same estimator gave 95.4\% coverage on correctly specified TI simulations with the same 24 shots (Fig.~\ref{fig:ideal}c). The excess lies in the device data, from drift over the 14~h or noise outside the model. Five of the 40 fits exceeded the $\chi^2$ limit, ten times the nominal rate, and none failed. A ten-ion check took 36~min of execution in four jobs, about 0.18~ms per single-qubit gate and shot, longer than the 110~$\mu$s gate~\cite{Chen2024}. The pulses on different ions were therefore likely not applied at the same time: at that rate a circuit of 1,500 Cliffords lasted about 2.2~s per shot, comparable with the listed $T_2$ of about 1~s~\cite{IonQForte}, and $\varepsilon$ includes error accumulated while an ion waits for the others. IonQ estimated 1,756~USD for the check with the ions sharing circuits; at the rates of our account, measuring one ion at a time would cost 12,050~USD, because every circuit carries a minimum charge.

\section{Discussion}
\label{sec:discussion}

The results support that a short Quantum Canary check returns estimates of $T_1$, $T_2$, $T_2^*$, $\Delta\omega$ and $\varepsilon$ with error bars calibrated in simulation for all but $T_2^*$ and trapped-ion $\Delta\omega$, a check of its own model and a test for change. On a full commercial chip its $T_1$ agreed with \QE{} once \QE{}'s decay floor was fixed, and its $T_2$ and $\Delta\omega$ agreed in the mean with limits of agreement wider than predicted, while its $\varepsilon$ remained 10--14\% below \QE{}'s floor-fixed value. It used about a quarter of the metered QPU time and a tenth of the shots. Its RB estimator is not new: the offset-free difference is that of Refs.~\cite{Muhonen2015,Fogarty2015,Harper2019,Helsen2019} and the longest sequence length that of Ref.~\cite{Harper2019}. What Canary adds is their combination with the relaxation, Ramsey and echo probes in one short job shared by uncoupled qubits, with uncertainties tested in simulation. It complements full characterization rather than replacing it. \QE{} with its floor fixed was more precise for $\varepsilon$ between repeats (5.5\% against 14.5\%, with 30,000 RB shots against 1,440 and the same sequences in both runs), measured SC $\Delta\omega$ better in simulation and raised more alarms, and a probe built only to detect changes in gate fidelity can be more sensitive than estimating the fidelity and then testing it~\cite{Chen2026}, which is what Canary's test does. \QE{}'s default analysis is not wrong in general: its bias on \kingston{} came from a free RB floor with sequences too short to approach it, in the configuration of IBM's tutorial, and fixing the floor removes most of it. The simulated comparison likewise sets Canary's prior-adapted design against that fixed configuration, not against \QE{} with adapted delays and lengths.

The study has limits. (i) The frequency range is finite, and five out-of-range offsets passed as GREEN; a delay at a non-integer ratio and a flag at the range limit would close this gap but are not in the tested version. (ii) Sensitivity to change is lower than with ten times more shots. (iii) On hardware, drift and error-bar calibration cannot be separated for $T_1$ and $\Delta\omega$, so the false-alarm rate of the test for change is established only in simulation, and \QE{}'s agreement with Canary's alarms is supporting evidence, not precisely confirmation. (iv) The IBM results cover one device for one hour, not day-scale behaviour~\cite{Carroll2022}, and the IonQ results one session with run-to-run scatter of unknown cause; the ions' pulses were not simultaneous, no ion was measured alone in runs A--D, and the cause and persistence of the difference between ions are untested. (v) Most hardware qubits were YELLOW, mostly from slow frequency noise, the frame-update advice fired on most qubits and the decoupling advice on about half, and relaxation fits exceeded their $\chi^2$ limit on 11--14\% of hardware qubits for reasons we have not identified. (vi) Simulated TI $\Delta\omega$ uncertainties were too small. (vii) $\varepsilon$ does not separate coherent from incoherent error, though it was insensitive to a coherent share up to 0.3 in simulation (Fig.~\ref{fig:robust}a). (viii) Canary's hardware $\varepsilon$ was 10--14\% below \QE{}'s floor-fixed value, and we did not refit \QE{}'s Hahn echo with a fixed baseline. (ix) Simulated drift and staleness parameters are anchored to laboratory devices or chosen, simulated SC coherence is weaker than typical Heron values, no simulated SC parameter changed within a check, and crosstalk did not act, so the simulations do not test the shared circuits. (x) We have not tested whether acting on Canary's reports improves compiled circuits or error mitigation, this is future work. The evidence that fresher calibration helps compilation is mixed~\cite{Kurniawan2024,Huo2025}. (xi) The comparator is IBM's fixed tutorial configuration; \QE{} with delays and RB lengths adapted to the priors was not simulated. (xii) The timing of each probe within a merged circuit is left to IBM's compiler; the data are consistent with the timing the models assume, but the package does not enforce it.

\section{Conclusion}
\label{sec:conclusion}

Quantum Canary estimates $T_1$, $T_2$, $T_2^*$, $\Delta\omega$ and $\varepsilon$ for every qubit from 74 circuits, in one job per IBM chip, with uncertainties, a model check and a test for change. In simulation its error bars for $T_1$, $T_2$, $\Delta\omega$ and $\varepsilon$ were calibrated except for trapped-ion $\Delta\omega$, and its errors matched or outperformed those of \QE{} in the standard configuration in seven of eight parameter--platform pairs with a tenth of the shots. On \kingston{} its $T_1$ agreed with \QE{} once \QE{}'s decay floor was fixed, its $T_2$ and $\Delta\omega$ agreed in the mean, and its $\varepsilon$ was 10--14\% lower than \QE{}'s floor-fixed estimate; it used 15~s of QPU time against 63~s, and \QE{} also flagged 38 of the 53 changes it reported over \QE{}'s interval, although its test for change is calibrated only in simulation. On IonQ Forte-1 it found a fourfold difference between ions that repeated across the four runs of one session and whose cause is untested. Whether such checks improve downstream results remains to be tested in future work.

\section*{Code and data availability}

The data and the scripts behind every figure, table and Appendix~\ref{app:derivations} are archived with Quantum Canary version 0.9.1, the release tagged v0.9.1~\cite{Canaryrepo}. The IBM and realistic-noise simulation data record commit \texttt{805ed93} in their metadata. The correctly specified simulation records none, and re-running its qubits reproduces the archived estimates and uncertainties to a relative $10^{-7}$. The IonQ runs were submitted with the code committed as \texttt{7c78979}, which reproduces the circuits IonQ received. The inversion and simulation modules are identical in these commits and in the archived release. Hardware data in the archive other than the \kingston{} run and IonQ runs A--D (commits \texttt{805ed93} and \texttt{7c78979}) are from old versions of the package and are not used. The simulations used Python 3.12, Qiskit 2.4.2, Qiskit Aer 0.17.2 and Qiskit Experiments 0.14.2; the hardware runs used Python 3.14, Qiskit 2.5.2, qiskit-ibm-runtime 0.50.0, Qiskit Experiments 0.14.2 and qiskit-ionq 1.1.1.

Quantum Canary is open source (MIT license) and available at \url{https://doi.org/10.5281/zenodo.24149838} and \url{https://github.com/singh-kishu257/quantum-canary}; \texttt{pip install quantum-canary==0.9.1} installs the version used here.

\begin{acknowledgments}
The author expresses gratitude to Dr. Charles W. Clark (JQI/NIST/QLab) for his valuable guidance and continued support throughout the project, and to Dr. Franz Klein (QLab/UMD) for providing access to IonQ Forte-class hardware, with cloud credits, through the UMD IonQ cloud organization. The author acknowledges the use of an AI assistant (Anthropic, Claude) for assistance with editing and refining text, programming, and auditing the algebra and calculus steps in the derivations. The author directed the work, verified all AI-assisted outputs, and retains sole accountability for the accuracy and integrity of the manuscript. We acknowledge the use of IBM Quantum services for this work. The views expressed are those of the author and do not reflect the official policy or position of IBM or the IBM Quantum team.
\end{acknowledgments}

\appendix

\section{Derivations}
\label{app:derivations}

The numerical results below are computed by \texttt{research/fig\_generation/derivations.py}~\cite{Canaryrepo}.

\subsection{Readout and the floor in Canary's RB difference}
\label{app:rb}

This subsection restates, with explicit readout error, the offset-free estimator of Harper \emph{et al.}~\cite{Harper2019}, who credit Refs.~\cite{Muhonen2015,Fogarty2015}. Assume gate-independent Markovian noise: each Clifford $C$ is implemented as $\Lambda\circ\mathcal{C}$, with $\Lambda$ any completely positive, trace-preserving map. Let $\rho_0$ be the prepared state, $M_0 = (1 - e_{10})|0\rangle\langle 0| + e_{01}|1\rangle\langle 1|$ the measurement operator of outcome 0, and let the final Clifford make the ideal sequence $U_e$, with $U_0 = I$ and $U_1 = X$. Averaging over sequences twirls the noise inside the sequence into $\mathcal{D}_p(\rho) = p\rho + (1-p)I/2$~\cite{Magesan2011,Magesan2012}, leaving only the noise after the last Clifford. With $\psi_e = U_e\rho_0U_e^\dagger$,
\begin{equation}
P_0^{(e)}(m) = p^m\,\mathrm{Tr}[M_0\Lambda(\psi_e)] + (1-p^m)\,\mathrm{Tr}[M_0\Lambda(I/2)].
\label{eq:app-single}
\end{equation}
The second term does not depend on $e$, so
\begin{equation}
D(m) = P_0^{(0)}(m) - P_0^{(1)}(m) = A\,p^m,
\label{eq:app-diff}
\end{equation}
with $A = \mathrm{Tr}[M_0\Lambda(\psi_0 - \psi_1)]$,
exactly, for any $\Lambda$, unital or not, and any readout error, provided both halves use the probability of the same outcome; for a pure $|0\rangle$ and no noise after the last Clifford, $A = 1 - e_{01} - e_{10}$. A single-ended survival instead approaches $\mathrm{Tr}[M_0\Lambda(I/2)]$, which a fit must estimate or assume (Appendix~\ref{app:qe}). Canary's noise is gate-dependent, since four of its Cliffords need no pulse. For gate-dependent noise the decay remains a single exponential up to small corrections~\cite{Magesan2012,Wallman2018}, but its rate is not in general the average infidelity of the gates~\cite{Proctor2017,Wallman2018}. As a check, with amplitude damping of probability 0.004 and a 0.02~rad over-rotation after every Clifford, $e_{01} = 0.03$, $e_{10} = 0.01$ and a 1\% preparation error, simulation of 3,000 random sequences per point gave $D(m)/p^m = 0.9369$, 0.9366, 0.9372 and 0.9359 at $m = 1$, 20, 100 and 300, against $A = 0.9368$; the single-ended floor was 0.512.

\subsection{A free-floor RB fit at three lengths}
\label{app:qe}

\QE{}'s default RB fit, $F(m) = a\alpha^m + b$~\cite{QEdocs}, has three parameters for the three lengths $m_k = 10$, 100 and 500. When a solution with $0 < \alpha < 1$ exists, it passes through the mean survivals $\bar F_k$, with $\alpha$ the root of
\begin{equation}
\frac{\alpha^{m_2} - \alpha^{m_3}}{\alpha^{m_1} - \alpha^{m_2}} = \frac{\bar F_2 - \bar F_3}{\bar F_1 - \bar F_2}.
\label{eq:app-interp}
\end{equation}
The fit thus has no residual, depends on the data only through the ratio of two small differences (chip-median survivals 0.988, 0.965 and 0.898 on \kingston{}), and lets its free floor absorb any departure from the assumed shape. On \QE{}1's counts the root exists for 139 of 154 qubits and reproduces the ratio of \QE{}'s default to floor-fixed gate error to within 0.2\% (median); the floor has a median of 0.82 and exceeds 1/2 on 94\% of them. Propagating the sampling errors of the means, the relative standard deviation of the error per Clifford is 56\% for the free fit and 7.3\% with the floor at 1/2 (median ratio 7.1). Noise alone biases the free fit upwards (data generated from each qubit's floor-fixed model with its sampling errors return, where the interpolation has a solution, a median free-fit error 1.95 times the input), and the data depart from a 1/2-floor exponential more often than chance ($\chi^2_1 > 3.84$ on 29\% of qubits, $> 10.83$ on 5\%), although standard errors from ten sequences inflate these fractions somewhat. Where the interpolation has a solution, the free fit returns a median of 3.86 times the floor-fixed error; over all 154 qubits the median ratio of \QE{}'s default to its floor-fixed error is 3.42. Using the unital asymptote $\tfrac12(1 + e_{01} - e_{10})$ [Eq.~(\ref{eq:app-single})] instead of 1/2 changes the floor-fixed error by a median of $+0.6\%$.

\subsection{Information per shot and the probe design}
\label{app:fisher}

A shot with outcome probability $p(\theta)$ carries the Fisher information $(\partial_\theta p)^2/[p(1-p)]$. The optima below are for ideal readout; the readout errors of Table~\ref{tab:sim} move them by a few percent. For relaxation, $p = e^{-x}$ with $x = \tau/T$, and
\begin{equation}
I = \frac{f(x)}{T^2}, \qquad f(x) = \frac{x^2 e^{-x}}{1 - e^{-x}},
\label{eq:app-f}
\end{equation}
which is largest where $x = 2(1 - e^{-x})$, at $x^* = 1.594$. For the echo, $p = \tfrac12(1 - e^{-x})$, and
\begin{equation}
I = \frac{g(x)}{T^2}, \qquad g(x) = \frac{x^2 e^{-2x}}{1 - e^{-2x}} = \frac{f(2x)}{4},
\label{eq:app-g}
\end{equation}
largest at $x^* = 0.797$. For each end state the RB signal has the same form when the variance between sequences is neglected: with $A = 1$, $P_0 = \tfrac12 \pm \tfrac12 e^{-km}$ with $k = -\ln(1 - 2r\varepsilon)$, so the best length is $m^* = 0.797/k \approx 0.48/\varepsilon$. Canary's $m_{\max} = 0.3/\varepsilon$ is shorter and equals $1/[2(1-p)]$, the longest length recommended in Ref.~\cite{Harper2019}. Canary's delays at 0.5, 1 and 1.5 times the prior carry 60\%, 90\% and 100\% of the maximum information per shot for relaxation and 90\%, 97\% and 73\% for the echo. Its longest RB length ($km = 0.5$ at the prior) carries 90\% at the prior error, at least as much for true errors from 1 to 2.35 times the prior, at least 80\% between 0.8 and 2.7 times, and 34\% and 46\% at a quarter and four times the prior.

\subsection{The frequency-offset range}
\label{app:alias}

Canary's Ramsey delays are $\tau_k = n_k\tau_{\min}$ with $n_k = 1$, 5, 10 and 15, so an offset $\Delta\omega + 2\pi j/\tau_{\min}$ with integer $j$ gives the same $\cos(\Delta\omega\,\tau_k)$ and $\sin(\Delta\omega\,\tau_k)$ at every delay; Eq.~(\ref{eq:ramsey}) predicts the same data, and neither the fit nor the $\chi^2$ test can tell the offsets apart. After rounding to the sample time the ratios $\tau_k/\tau_{\min}$ on \kingston{} differ from the integers $n_k$ by at most 0.014 (median 0.001), so at a 1~kHz offset, without decay, offsets one or two multiples of $1/\tau_{\min}$ apart change the predicted probabilities by at most 0.085 (median 0.005; at most 0.023 in the $x$ quadrature alone). The change is below 0.02, about the shot noise of a 600-shot point, on all but 13 of the 154 qubits, and there the $\chi^2$ test cannot detect the alias. Of the 42 reports on the 14 out-of-range qubits (Table~\ref{tab:h5}), 17 stopped at the range limit, 16 differed from the nearest \QE{} run by $j/\tau_{\min}$ ($j = -2$, $\pm1$ or $+4$; the bound above covers $|j| \le 2$) to within 3~kHz, 2 agreed with \QE{}, 5 were otherwise wrong and 2 had no \QE{} value. Of the six GREEN reports, four were such aliases, one agreed with \QE{} and one was on a qubit whose \QE{} offset lay at the edge of Canary's range.

\subsection{Uncertainties and the Cram\'er--Rao bound}
\label{app:crb}

For each of the 1,000 correctly specified qubits we rebuilt the qubit and its prior from its seed and computed the Fisher information of Canary's design at the true parameters from Eqs.~(\ref{eq:t1})--(\ref{eq:rb}) with readout error and binomial noise, treating $T_2^*$ and $\Delta\omega$ jointly for Ramsey and $A$ and $\varepsilon$ jointly for RB, with the floor known (which can only lower the bound). The median ratio of Canary's reported $\sigma$ to the Cram\'er--Rao bound was 0.98--1.03 for the four parameters on both platforms, and the efficiency, the inverse variance of $(\hat\theta - \theta)/\sigma_{\mathrm{CRB}}$ over the qubits, was 0.89--1.12, consistent with 1 within the $\pm0.13$ ($2\sigma$) uncertainty from 500 qubits. Thus, within its design Quantum Canary extracts essentially all the information its shots contain. Under misspecified noise the bound does not apply.

\clearpage
\section{Supplementary simulation results}
\label{app:supp-sim}

Figure~\ref{fig:robust} and Table~\ref{tab:s6} give the robustness analysis of Sec.~\ref{sec:res-budget}, and Tables~\ref{tab:s1}--\ref{tab:s5} the remaining simulation results.

\setcounter{figure}{0}
\renewcommand{\thefigure}{S\arabic{figure}}
\renewcommand{\theHfigure}{S\arabic{figure}}
\renewcommand{\thetable}{S\arabic{table}}
\renewcommand{\theHtable}{S\arabic{table}}
\setcounter{table}{0}

\begin{figure*}[t]
\centering
\includegraphics[width=\textwidth]{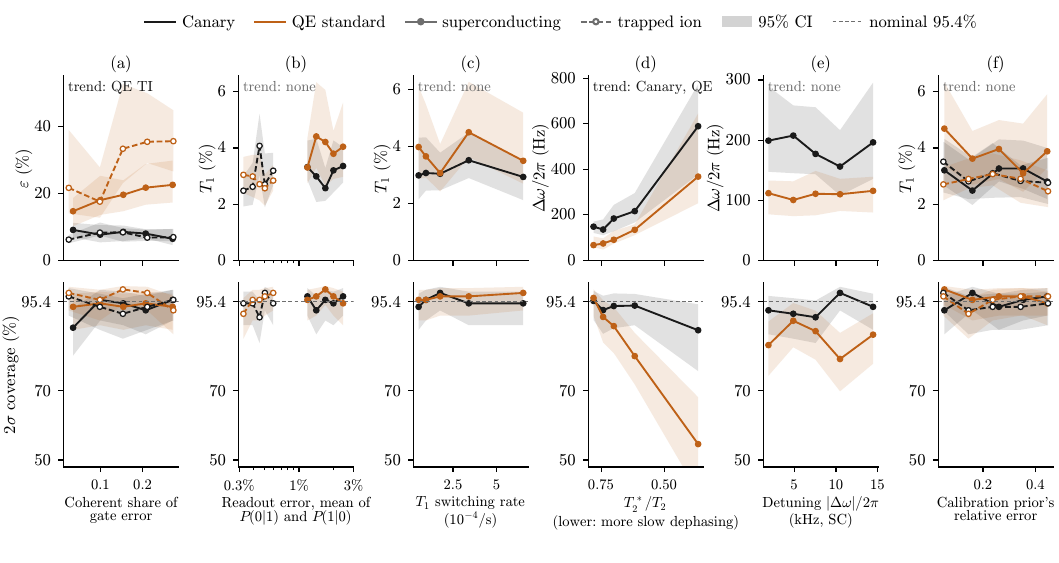}
\caption{Robustness under realistic noise: Canary (8,640 shots) and \QE{} in the standard configuration (92,000 shots) across every condition that differs between the simulated qubits, each against the parameter whose probe model it enters most directly: (a) coherent share of the gate error; (b) readout error, the mean of $P(0|1)$ and $P(1|0)$; (c) $T_1$ switching rate per direction, half the Lorentzian rate of Table~\ref{tab:sim} (SC); (d) $T_2^*/T_2$ (SC; lower means more slow dephasing); (e) size of the frequency offset (SC); (f) error envelope $f$ of the calibration prior. Qubits in fifths of the condition; top, median absolute error with its 95\% confidence interval; bottom, $2\sigma$ coverage with its 95\% interval. ``Trend'' lists the significant Spearman correlations of the condition with the per-qubit error (Holm over all 80 tests of Table~\ref{tab:s6}). Mechanisms of fixed strength ($T_1$ drift, frequency drift, motional heating, detuning during pulses, drift during the check) act on every qubit with its own realization and are not varied. Failed \QE{} fits are excluded.}
\label{fig:robust}
\end{figure*}

\begin{table*}[!t]
\centering
\footnotesize
\caption{Accuracy and error-bar calibration per arm (successful fits only; $n$ of 500). Coverage: \% of qubits with $|z| \leq 1$ and $|z| \leq 2$, $z$ = (estimate $-$ truth)/$\sigma$.}
\label{tab:s1}
\begin{adjustbox}{max width=\linewidth}
\begin{tabular}{lllrrrrrrr}
\hline
Platform & Method & Parameter & $n$ & Median & 90th pct. & Median signed [95\% CI] & Cov. 68.3 & Cov. 95.4 & sd($z$) \\
\hline
SC & Canary & $T_1$ (\%) & 500 & 3.13 & 7.88 & $-$0.639 [$-$1.24, $-$0.167] & 68.4 & 95.6 & 1.02 \\
SC & Canary & $T_2$ (\%) & 500 & 5.33 & 12.5 & $-$1.51 [$-$2.31, $-$0.499] & 70.0 & 94.8 & 0.957 \\
SC & Canary & $\Delta\omega/2\pi$ (Hz) & 500 & 190 & 634 & $-$21.5 [$-$47.7, 10.2] & 69.6 & 93.6 & 1.01 \\
SC & Canary & $\varepsilon$ (\%) & 500 & 7.95 & 19.6 & $-$0.320 [$-$0.881, 1.01] & 62.8 & 93.6 & 1.09 \\
\hline
SC & Canary (repeat) & $T_1$ (\%) & 500 & 3.41 & 7.84 & $-$0.256 [$-$0.792, 0.396] & 66.6 & 94.8 & 1.03 \\
SC & Canary (repeat) & $T_2$ (\%) & 500 & 5.27 & 12.3 & $-$1.10 [$-$1.89, $-$0.446] & 70.6 & 96.0 & 0.974 \\
SC & Canary (repeat) & $\Delta\omega/2\pi$ (Hz) & 500 & 209 & 698 & $-$1.29 [$-$34.8, 27.4] & 66.0 & 95.0 & 1.08 \\
SC & Canary (repeat) & $\varepsilon$ (\%) & 500 & 7.09 & 19.4 & $-$0.0961 [$-$1.38, 1.28] & 67.0 & 95.2 & 1.03 \\
\hline
SC & QE, equal shots & $T_1$ (\%) & 498 & 9.90 & 37.6 & 0.957 [$-$0.169, 2.23] & 75.5 & 94.4 & 0.987 \\
SC & QE, equal shots & $T_2$ (\%) & 500 & 10.3 & 26.2 & $-$0.0960 [$-$1.66, 0.943] & 68.6 & 96.8 & 0.967 \\
SC & QE, equal shots & $\Delta\omega/2\pi$ (Hz) & 500 & 264 & 787 & $-$70.6 [$-$121, $-$42.4] & 67.0 & 91.8 & 25.2 \\
SC & QE, equal shots & $\varepsilon$ (\%) & 499 & 53.4 & 153 & 1.88 [$-$8.41, 10.8] & 80.0 & 97.6 & 0.802 \\
\hline
SC & QE standard & $T_1$ (\%) & 500 & 3.84 & 15.0 & 0.775 [0.150, 1.40] & 72.2 & 96.8 & 0.934 \\
SC & QE standard & $T_2$ (\%) & 500 & 5.02 & 13.7 & 0.772 [$-$0.240, 1.99] & 68.8 & 95.4 & 0.995 \\
SC & QE standard & $\Delta\omega/2\pi$ (Hz) & 500 & 110 & 381 & $-$78.1 [$-$97.0, $-$60.1] & 54.6 & 85.0 & 1.22 \\
SC & QE standard & $\varepsilon$ (\%) & 500 & 18.7 & 56.9 & $-$0.873 [$-$3.27, 1.98] & 65.2 & 94.4 & 1.05 \\
\hline
TI & Canary & $T_1$ (\%) & 500 & 2.94 & 7.45 & $-$0.226 [$-$0.869, 0.208] & 67.4 & 94.8 & 1.02 \\
TI & Canary & $T_2$ (\%) & 500 & 5.20 & 10.7 & $-$0.335 [$-$1.27, 0.434] & 73.2 & 97.8 & 0.879 \\
TI & Canary & $\Delta\omega/2\pi$ (Hz) & 500 & 0.0313 & 0.0906 & $-$0.00212 [$-$0.00708, 0.00298] & 57.4 & 81.8 & 2.08 \\
TI & Canary & $\varepsilon$ (\%) & 500 & 7.40 & 18.8 & 0.902 [$-$0.260, 2.37] & 65.6 & 94.6 & 1.11 \\
\hline
TI & Canary (repeat) & $T_1$ (\%) & 500 & 2.96 & 7.36 & $-$0.189 [$-$0.652, 0.351] & 69.0 & 94.6 & 0.986 \\
TI & Canary (repeat) & $T_2$ (\%) & 500 & 4.84 & 12.3 & $-$0.414 [$-$1.10, 0.234] & 71.4 & 96.0 & 0.945 \\
TI & Canary (repeat) & $\Delta\omega/2\pi$ (Hz) & 500 & 0.0328 & 0.104 & $-$0.000664 [$-$0.00630, 0.00511] & 49.4 & 82.6 & 2.48 \\
TI & Canary (repeat) & $\varepsilon$ (\%) & 500 & 7.40 & 19.5 & $-$1.16 [$-$2.20, $-$0.253] & 62.4 & 91.6 & 1.15 \\
\hline
TI & QE, equal shots & $T_1$ (\%) & 500 & 6.61 & 17.9 & 0.262 [$-$0.597, 1.28] & 73.8 & 97.0 & 0.903 \\
TI & QE, equal shots & $T_2$ (\%) & 500 & 14.2 & 43.9 & 2.31 [0.179, 5.27] & 77.2 & 96.6 & 0.938 \\
TI & QE, equal shots & $\Delta\omega/2\pi$ (Hz) & 485 & 0.114 & 0.272 & 0.00877 [$-$0.0115, 0.0280] & 33.8 & 53.4 & 70.7 \\
TI & QE, equal shots & $\varepsilon$ (\%) & 480 & 54.6 & 299 & $-$4.23 [$-$16.5, 9.40] & 77.5 & 95.2 & 0.869 \\
\hline
TI & QE standard & $T_1$ (\%) & 500 & 2.82 & 6.64 & $-$0.276 [$-$0.743, 0.352] & 73.2 & 95.8 & 0.959 \\
TI & QE standard & $T_2$ (\%) & 500 & 6.85 & 18.2 & 0.132 [$-$1.07, 1.73] & 71.0 & 96.2 & 0.953 \\
TI & QE standard & $\Delta\omega/2\pi$ (Hz) & 494 & 0.0806 & 0.232 & 0.00230 [$-$0.0127, 0.0158] & 15.4 & 28.3 & 586 \\
TI & QE standard & $\varepsilon$ (\%) & 500 & 29.6 & 89.2 & $-$2.67 [$-$6.58, 0.991] & 75.2 & 96.8 & 0.909 \\
\hline
\end{tabular}
\end{adjustbox}
\end{table*}

\begin{table*}[!t]
\centering
\footnotesize
\caption{False alarms of \texttt{compare()} between two Canary checks of the same unchanged qubit (independent RB sequences and shot noise): \% of qubits flagged [95\% CI], with $\chi^2$-inflated $\sigma$ and Holm correction over the four parameters at family level 4.55\%.}
\label{tab:s2}
\begin{adjustbox}{max width=\linewidth}
\begin{tabular}{lrccccc}
\hline
Platform & $n$ & $T_1$ & $T_2$ & $\Delta\omega$ & $\varepsilon$ & Any parameter \\
\hline
SC & 500 & 0.8 [0.2, 2.0] & 0.8 [0.2, 2.0] & 0.2 [0.0, 1.1] & 1.2 [0.4, 2.6] & 2.8 [1.5, 4.7] \\
TI & 500 & 1.2 [0.4, 2.6] & 0.4 [0.0, 1.4] & 1.2 [0.4, 2.6] & 1.6 [0.7, 3.1] & 4.2 [2.6, 6.3] \\
\hline
\end{tabular}
\end{adjustbox}
\end{table*}

\begin{table*}[!t]
\centering
\footnotesize
\caption{Robustness: median absolute error of Canary / QE standard in thirds of the coherent share of the gate error and of the calibration prior's relative error (about 167 qubits each).}
\label{tab:s3}
\begin{adjustbox}{max width=\linewidth}
\begin{tabular}{lllcccc}
\hline
Platform & Factor & Third & $T_1$ (\%) & $T_2$ (\%) & $\Delta\omega/2\pi$ (Hz) & $\varepsilon$ (\%) \\
\hline
SC & Coherent fraction & 0.00125--0.110 & 2.77 / 3.46 & 5.55 / 4.67 & 169 / 111 & 8.79 / 15.6 \\
SC & Coherent fraction & 0.110--0.198 & 2.88 / 4.11 & 5.16 / 5.55 & 177 / 98.9 & 7.47 / 19.8 \\
SC & Coherent fraction & 0.198--0.299 & 3.83 / 4.00 & 5.32 / 4.84 & 206 / 115 & 7.30 / 21.6 \\
SC & Prior error & 0.00206--0.171 & 3.22 / 4.14 & 4.90 / 4.56 & 201 / 98.0 & 7.42 / 18.0 \\
SC & Prior error & 0.171--0.330 & 3.06 / 3.53 & 5.01 / 5.27 & 207 / 106 & 8.08 / 20.6 \\
SC & Prior error & 0.330--0.499 & 2.97 / 3.73 & 6.12 / 5.55 & 152 / 117 & 8.36 / 18.4 \\
\hline
TI & Coherent fraction & 0.000133--0.105 & 2.59 / 3.09 & 5.09 / 7.79 & 0.0293 / 0.0808 & 7.45 / 19.5 \\
TI & Coherent fraction & 0.105--0.201 & 3.12 / 2.67 & 5.77 / 6.34 & 0.0312 / 0.0809 & 7.58 / 30.5 \\
TI & Coherent fraction & 0.201--0.300 & 3.01 / 2.85 & 5.11 / 6.46 & 0.0344 / 0.0804 & 6.99 / 35.1 \\
TI & Prior error & 0.00248--0.156 & 3.25 / 2.81 & 5.11 / 5.75 & 0.0315 / 0.0797 & 7.18 / 27.7 \\
TI & Prior error & 0.156--0.327 & 2.95 / 2.93 & 5.17 / 6.38 & 0.0298 / 0.0898 & 7.46 / 27.4 \\
TI & Prior error & 0.327--0.500 & 2.76 / 2.52 & 5.41 / 7.83 & 0.0313 / 0.0794 & 7.51 / 32.9 \\
\hline
\end{tabular}
\end{adjustbox}
\end{table*}

\begin{table*}[!t]
\centering
\footnotesize
\caption{Canary's model checks in the NISQ regime: \% of qubits over each probe's $\chi^2$/dof limit (nominal 1.25\% under a correct model), \% per health status, and \% of qubits whose simulated $T_2^*/T_2$ is below 0.8, the YELLOW decoupling rule (not stored for trapped ions).}
\label{tab:s4}
\begin{adjustbox}{max width=\linewidth}
\begin{tabular}{llccccrrrr}
\hline
Platform & Arm & $T_1$ $\chi^2$ flag & $T_2$ $\chi^2$ flag & $\Delta\omega$ $\chi^2$ flag & $\varepsilon$ $\chi^2$ flag & GREEN & YELLOW & RED & True $T_2^*/T_2 < 0.8$ \\
\hline
SC & Canary & 1.8 & 1.2 & 24.0 & 2.2 & 15.8 & 84.2 & 0.0 & 93.4 \\
SC & Canary (repeat) & 0.6 & 1.4 & 25.4 & 2.4 & 17.0 & 83.0 & 0.0 & 93.4 \\
TI & Canary & 1.0 & 1.4 & 25.0 & 1.8 & 52.0 & 48.0 & 0.0 & -- \\
TI & Canary (repeat) & 1.2 & 1.6 & 25.4 & 2.8 & 52.0 & 48.0 & 0.0 & -- \\
\hline
\end{tabular}
\end{adjustbox}
\end{table*}

\begin{table}[!t]
\centering
\footnotesize
\caption{Failed QE fits along the shot sweep (Canary: none at any budget).}
\label{tab:s5}
\begin{adjustbox}{max width=\linewidth}
\begin{tabular}{lrcccc}
\hline
Platform & Shots & $T_1$ & $T_2$ & $\Delta\omega$ & $\varepsilon$ \\
\hline
SC & 1,079 & 5/200 & 1/200 & 11/200 & 34/200 \\
SC & 2,141 & 3/200 & 0/200 & 4/200 & 8/200 \\
SC & 4,324 & 3/200 & 0/200 & 0/200 & 2/200 \\
SC & 8,648 & 2/200 & 0/200 & 0/200 & 0/200 \\
SC & 17,296 & 0/200 & 0/200 & 0/200 & 0/200 \\
SC & 34,567 & 0/200 & 0/200 & 0/200 & 0/200 \\
SC & 69,117 & 0/200 & 0/200 & 0/200 & 0/200 \\
SC & 138,251 & 0/200 & 0/200 & 0/200 & 0/200 \\
\hline
TI & 1,079 & 37/200 & 0/200 & 21/200 & 71/200 \\
TI & 2,141 & 15/200 & 0/200 & 13/200 & 24/200 \\
TI & 4,324 & 1/200 & 0/200 & 7/200 & 5/200 \\
TI & 8,648 & 2/200 & 0/200 & 2/200 & 3/200 \\
TI & 17,296 & 0/200 & 0/200 & 3/200 & 0/200 \\
TI & 34,567 & 0/200 & 0/200 & 1/200 & 0/200 \\
TI & 69,117 & 0/200 & 0/200 & 4/200 & 0/200 \\
TI & 138,251 & 0/200 & 0/200 & 1/200 & 0/200 \\
\hline
\end{tabular}
\end{adjustbox}
\end{table}

\begin{table*}[!t]
\centering
\footnotesize
\caption{Robustness, every condition that differs between the simulated qubits against every parameter and both tools (Canary; QE in the standard configuration). Qubits in fifths of the condition; Spearman $\rho$ of the condition (signed so that positive means the error grows as the condition worsens) with the per-qubit |error|; $p$ Holm-corrected over all 80 tests (* $<$ 0.05). Fixed-strength mechanisms (T1 drift, frequency drift, motional heating, detuning during gates) are not varied. Part 1: superconducting qubits.}
\label{tab:s6}
\begin{adjustbox}{max width=\linewidth}
\begin{tabular}{llllcccc}
\hline
Platform & Condition & Parameter & Tool & Median |error|, best to worst fifth & 2$\sigma$ coverage, best to worst fifth (\%) & Spearman $\rho$ & $p$ (Holm) \\
\hline
SC & Coherent share of gate error & $T_1$ & Canary & 3.02 to 3.28 \% & 97 to 94 & +0.08 & 1.0e+00 \\
SC & Coherent share of gate error & $T_1$ & QE standard & 3.31 to 4.60 \% & 93 to 96 & +0.04 & 1.0e+00 \\
SC & Coherent share of gate error & $T_2$ & Canary & 5.45 to 5.42 \% & 96 to 94 & +0.02 & 1.0e+00 \\
SC & Coherent share of gate error & $T_2$ & QE standard & 4.54 to 4.77 \% & 94 to 99 & $-$0.04 & 1.0e+00 \\
SC & Coherent share of gate error & $\Delta\omega/2\pi$ & Canary & 155 to 208 Hz & 95 to 93 & +0.07 & 1.0e+00 \\
SC & Coherent share of gate error & $\Delta\omega/2\pi$ & QE standard & 113 to 113 Hz & 83 to 86 & +0.02 & 1.0e+00 \\
SC & Coherent share of gate error & $\varepsilon$ & Canary & 9.07 to 6.42 \% & 88 to 96 & $-$0.04 & 1.0e+00 \\
SC & Coherent share of gate error & $\varepsilon$ & QE standard & 14.6 to 22.5 \% & 94 to 94 & +0.12 & 5.2e-01 \\
SC & Readout error & $T_1$ & Canary & 3.32 to 3.36 \% & 97 to 97 & $-$0.00 & 1.0e+00 \\
SC & Readout error & $T_1$ & QE standard & 3.31 to 4.04 \% & 96 to 95 & +0.01 & 1.0e+00 \\
SC & Readout error & $T_2$ & Canary & 4.96 to 5.22 \% & 97 to 97 & $-$0.04 & 1.0e+00 \\
SC & Readout error & $T_2$ & QE standard & 4.07 to 5.74 \% & 99 to 98 & +0.11 & 1.0e+00 \\
SC & Readout error & $\Delta\omega/2\pi$ & Canary & 201 to 205 Hz & 91 to 94 & +0.00 & 1.0e+00 \\
SC & Readout error & $\Delta\omega/2\pi$ & QE standard & 129 to 86.8 Hz & 81 to 91 & $-$0.04 & 1.0e+00 \\
SC & Readout error & $\varepsilon$ & Canary & 6.47 to 9.39 \% & 94 to 95 & +0.01 & 1.0e+00 \\
SC & Readout error & $\varepsilon$ & QE standard & 18.0 to 20.3 \% & 94 to 95 & +0.03 & 1.0e+00 \\
SC & T1 switching rate & $T_1$ & Canary & 2.98 to 2.93 \% & 94 to 95 & +0.02 & 1.0e+00 \\
SC & T1 switching rate & $T_1$ & QE standard & 3.98 to 3.50 \% & 96 to 98 & +0.00 & 1.0e+00 \\
SC & T1 switching rate & $T_2$ & Canary & 5.37 to 5.33 \% & 96 to 96 & $-$0.01 & 1.0e+00 \\
SC & T1 switching rate & $T_2$ & QE standard & 4.79 to 4.74 \% & 97 to 97 & +0.01 & 1.0e+00 \\
SC & T1 switching rate & $\Delta\omega/2\pi$ & Canary & 223 to 173 Hz & 94 to 95 & $-$0.03 & 1.0e+00 \\
SC & T1 switching rate & $\Delta\omega/2\pi$ & QE standard & 116 to 107 Hz & 82 to 82 & $-$0.03 & 1.0e+00 \\
SC & T1 switching rate & $\varepsilon$ & Canary & 11.1 to 6.74 \% & 89 to 95 & $-$0.11 & 8.8e-01 \\
SC & T1 switching rate & $\varepsilon$ & QE standard & 16.5 to 19.5 \% & 96 to 95 & +0.01 & 1.0e+00 \\
SC & T2*/T2 (lower worse) & $T_1$ & Canary & 2.86 to 3.11 \% & 97 to 93 & +0.01 & 1.0e+00 \\
SC & T2*/T2 (lower worse) & $T_1$ & QE standard & 3.78 to 3.44 \% & 97 to 95 & +0.01 & 1.0e+00 \\
SC & T2*/T2 (lower worse) & $T_2$ & Canary & 5.32 to 5.52 \% & 97 to 91 & +0.06 & 1.0e+00 \\
SC & T2*/T2 (lower worse) & $T_2$ & QE standard & 5.84 to 5.51 \% & 97 to 95 & $-$0.00 & 1.0e+00 \\
SC & T2*/T2 (lower worse) & $\Delta\omega/2\pi$ & Canary & 148 to 590 Hz & 96 to 87 & +0.30 & 4.6e-10 * \\
SC & T2*/T2 (lower worse) & $\Delta\omega/2\pi$ & QE standard & 66.9 to 368 Hz & 97 to 55 & +0.39 & 1.3e-17 * \\
SC & T2*/T2 (lower worse) & $\varepsilon$ & Canary & 6.09 to 9.28 \% & 94 to 89 & +0.10 & 1.0e+00 \\
SC & T2*/T2 (lower worse) & $\varepsilon$ & QE standard & 20.5 to 18.0 \% & 97 to 89 & $-$0.00 & 1.0e+00 \\
SC & Detuning size & $T_1$ & Canary & 2.95 to 3.21 \% & 93 to 96 & +0.01 & 1.0e+00 \\
SC & Detuning size & $T_1$ & QE standard & 3.74 to 3.56 \% & 96 to 99 & +0.02 & 1.0e+00 \\
SC & Detuning size & $T_2$ & Canary & 4.97 to 4.56 \% & 94 to 95 & $-$0.01 & 1.0e+00 \\
SC & Detuning size & $T_2$ & QE standard & 5.47 to 5.62 \% & 94 to 97 & +0.02 & 1.0e+00 \\
SC & Detuning size & $\Delta\omega/2\pi$ & Canary & 199 to 196 Hz & 93 to 94 & $-$0.03 & 1.0e+00 \\
SC & Detuning size & $\Delta\omega/2\pi$ & QE standard & 112 to 116 Hz & 83 to 86 & $-$0.00 & 1.0e+00 \\
SC & Detuning size & $\varepsilon$ & Canary & 6.31 to 7.55 \% & 91 to 97 & +0.08 & 1.0e+00 \\
SC & Detuning size & $\varepsilon$ & QE standard & 17.6 to 16.2 \% & 88 to 97 & $-$0.01 & 1.0e+00 \\
SC & Prior error & $T_1$ & Canary & 3.21 to 2.80 \% & 93 to 97 & +0.00 & 1.0e+00 \\
SC & Prior error & $T_1$ & QE standard & 4.69 to 3.88 \% & 99 to 95 & $-$0.02 & 1.0e+00 \\
SC & Prior error & $T_2$ & Canary & 5.33 to 6.67 \% & 98 to 94 & +0.09 & 1.0e+00 \\
SC & Prior error & $T_2$ & QE standard & 4.80 to 5.75 \% & 97 to 95 & +0.03 & 1.0e+00 \\
SC & Prior error & $\Delta\omega/2\pi$ & Canary & 185 to 148 Hz & 91 to 96 & $-$0.08 & 1.0e+00 \\
SC & Prior error & $\Delta\omega/2\pi$ & QE standard & 92.2 to 117 Hz & 85 to 86 & +0.01 & 1.0e+00 \\
SC & Prior error & $\varepsilon$ & Canary & 7.90 to 8.45 \% & 90 to 94 & +0.01 & 1.0e+00 \\
SC & Prior error & $\varepsilon$ & QE standard & 18.3 to 16.0 \% & 94 to 92 & $-$0.01 & 1.0e+00 \\
\hline
\end{tabular}
\end{adjustbox}
\end{table*}
\addtocounter{table}{-1}
\begin{table*}[!t]
\centering
\footnotesize
\caption{(Continued.) Part 2: trapped ions.}
\label{tab:s6b}
\begin{adjustbox}{max width=\linewidth}
\begin{tabular}{llllcccc}
\hline
Platform & Condition & Parameter & Tool & Median |error|, best to worst fifth & 2$\sigma$ coverage, best to worst fifth (\%) & Spearman $\rho$ & $p$ (Holm) \\
\hline
TI & Coherent share of gate error & $T_1$ & Canary & 2.67 to 2.93 \% & 93 to 97 & +0.03 & 1.0e+00 \\
TI & Coherent share of gate error & $T_1$ & QE standard & 3.47 to 2.76 \% & 96 to 97 & $-$0.10 & 1.0e+00 \\
TI & Coherent share of gate error & $T_2$ & Canary & 5.34 to 4.66 \% & 99 to 97 & $-$0.04 & 1.0e+00 \\
TI & Coherent share of gate error & $T_2$ & QE standard & 7.32 to 6.06 \% & 95 to 97 & $-$0.05 & 1.0e+00 \\
TI & Coherent share of gate error & $\Delta\omega/2\pi$ & Canary & 0.0307 to 0.0362 Hz & 81 to 86 & +0.07 & 1.0e+00 \\
TI & Coherent share of gate error & $\Delta\omega/2\pi$ & QE standard & 0.0768 to 0.0932 Hz & 33 to 24 & +0.05 & 1.0e+00 \\
TI & Coherent share of gate error & $\varepsilon$ & Canary & 6.18 to 6.93 \% & 97 to 96 & +0.01 & 1.0e+00 \\
TI & Coherent share of gate error & $\varepsilon$ & QE standard & 21.6 to 35.5 \% & 98 to 93 & +0.19 & 1.9e-03 * \\
TI & Readout error & $T_1$ & Canary & 2.48 to 3.19 \% & 95 to 95 & +0.05 & 1.0e+00 \\
TI & Readout error & $T_1$ & QE standard & 3.04 to 2.84 \% & 92 to 98 & $-$0.06 & 1.0e+00 \\
TI & Readout error & $T_2$ & Canary & 5.06 to 4.38 \% & 96 to 100 & $-$0.01 & 1.0e+00 \\
TI & Readout error & $T_2$ & QE standard & 7.44 to 6.24 \% & 97 to 96 & $-$0.01 & 1.0e+00 \\
TI & Readout error & $\Delta\omega/2\pi$ & Canary & 0.0252 to 0.0332 Hz & 82 to 84 & $-$0.00 & 1.0e+00 \\
TI & Readout error & $\Delta\omega/2\pi$ & QE standard & 0.0808 to 0.0865 Hz & 27 to 28 & +0.02 & 1.0e+00 \\
TI & Readout error & $\varepsilon$ & Canary & 6.50 to 7.50 \% & 94 to 96 & +0.05 & 1.0e+00 \\
TI & Readout error & $\varepsilon$ & QE standard & 26.0 to 30.9 \% & 97 to 100 & +0.04 & 1.0e+00 \\
TI & Detuning size & $T_1$ & Canary & 2.73 to 2.84 \% & 94 to 94 & $-$0.04 & 1.0e+00 \\
TI & Detuning size & $T_1$ & QE standard & 3.04 to 2.42 \% & 96 to 96 & $-$0.04 & 1.0e+00 \\
TI & Detuning size & $T_2$ & Canary & 6.08 to 5.00 \% & 96 to 99 & $-$0.04 & 1.0e+00 \\
TI & Detuning size & $T_2$ & QE standard & 6.50 to 6.88 \% & 98 to 97 & $-$0.01 & 1.0e+00 \\
TI & Detuning size & $\Delta\omega/2\pi$ & Canary & 0.0391 to 0.0301 Hz & 73 to 86 & $-$0.07 & 1.0e+00 \\
TI & Detuning size & $\Delta\omega/2\pi$ & QE standard & 0.0847 to 0.0873 Hz & 23 to 36 & $-$0.05 & 1.0e+00 \\
TI & Detuning size & $\varepsilon$ & Canary & 7.53 to 6.50 \% & 94 to 96 & $-$0.01 & 1.0e+00 \\
TI & Detuning size & $\varepsilon$ & QE standard & 33.3 to 26.9 \% & 98 to 97 & $-$0.02 & 1.0e+00 \\
TI & Prior error & $T_1$ & Canary & 3.51 to 2.76 \% & 98 to 95 & $-$0.03 & 1.0e+00 \\
TI & Prior error & $T_1$ & QE standard & 2.70 to 2.46 \% & 97 to 97 & $-$0.02 & 1.0e+00 \\
TI & Prior error & $T_2$ & Canary & 4.76 to 4.96 \% & 97 to 96 & +0.04 & 1.0e+00 \\
TI & Prior error & $T_2$ & QE standard & 5.34 to 7.29 \% & 98 to 96 & +0.12 & 6.1e-01 \\
TI & Prior error & $\Delta\omega/2\pi$ & Canary & 0.0301 to 0.0292 Hz & 82 to 84 & $-$0.01 & 1.0e+00 \\
TI & Prior error & $\Delta\omega/2\pi$ & QE standard & 0.0804 to 0.0881 Hz & 27 to 27 & $-$0.00 & 1.0e+00 \\
TI & Prior error & $\varepsilon$ & Canary & 6.97 to 7.56 \% & 99 to 94 & +0.03 & 1.0e+00 \\
TI & Prior error & $\varepsilon$ & QE standard & 28.0 to 36.8 \% & 98 to 94 & +0.06 & 1.0e+00 \\
\hline
\end{tabular}
\end{adjustbox}
\end{table*}

\clearpage
\section{Supplementary hardware results}
\label{app:supp-hw}

\begin{figure*}[t]
\centering
\includegraphics[width=\textwidth]{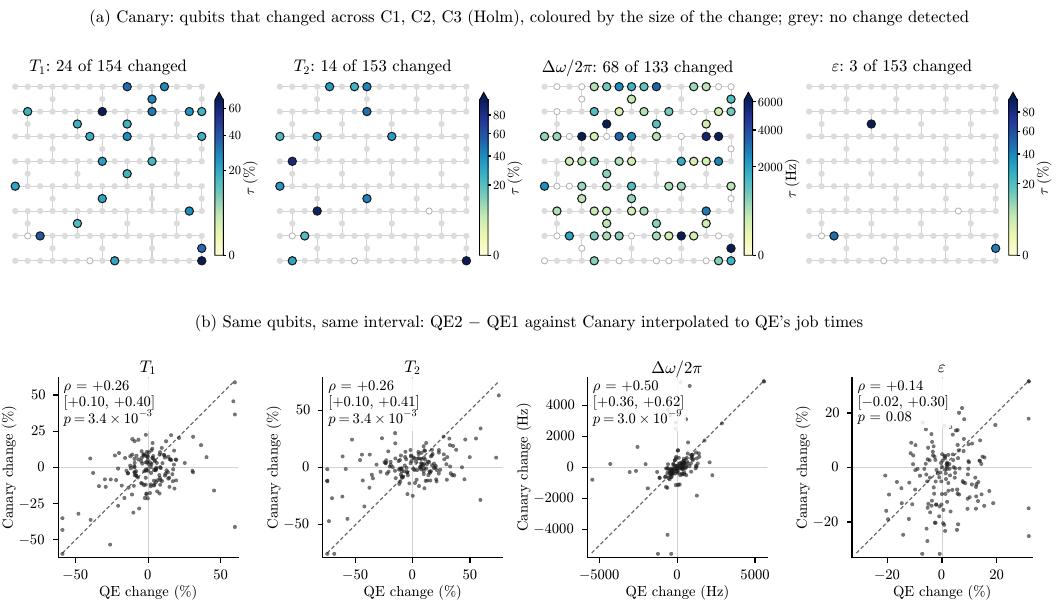}
\caption{Drift on IBM \kingston{} over the run C1, \QE{}1, C2, \QE{}2, C3 (about one hour). (a) Each qubit on the chip's layout (from IBM's coupling map). Coloured, Canary's value changed across its three checks ($Q$ test with 2 degrees of freedom, on the uncertainties of Canary's drift test, Holm-corrected over every qubit and parameter), with the colour giving the size of the change beyond the error bars (between-check standard deviation $\tau$, as a percentage of the qubit's mean; $\Delta\omega$ in Hz; square-root scale). Filled grey, no change detected ($\tau$ is not shown there: with three checks it exceeds zero by chance for 37\% of unchanged qubits). Open grey, not analysed. (b) Per qubit, \QE{}'s change \QE{}2 $-$ \QE{}1 against Canary's change over the same interval, its values interpolated linearly to the times of \QE{}'s jobs; dashed, equal changes; Spearman $\rho$ with its 95\% confidence interval and Holm-corrected $p$. \QE{}: floor-fixed refits for $T_1$ and $\varepsilon$; $\Delta\omega$ only where both \QE{} values lie inside Canary's range; points beyond the 98th percentile are drawn at the edge.}
\label{fig:drift}
\end{figure*}

Figure~\ref{fig:drift} shows the drift that Canary detected on \kingston{} and its comparison with \QE{} (Sec.~\ref{sec:res-drift}), and Tables~\ref{tab:h1}--\ref{tab:h9} give the full hardware results.

\renewcommand{\thetable}{H\arabic{table}}
\renewcommand{\theHtable}{H\arabic{table}}
\setcounter{table}{0}
\begin{table*}[!t]
\centering
\footnotesize
\caption{Bland--Altman agreement of Canary (mean of the two checks either side of each QE run) with qiskit-experiments in the standard configuration on all operational qubits of ibm\_kingston. Differences are Canary $-$ QE, relative to the pair mean ($\Delta\omega$: in Hz). `Floor fixed': qiskit-experiments' own analysis re-run on its raw counts with the decay floor fixed (RB asymptote 1/2, its value for symmetric readout and unital noise; $T_1$ offset at IBM's P(1$|$0)); the default re-run reproduces every saved value. `Within Canary range': qubits whose QE detuning lies inside Canary's unambiguous Ramsey range (Table H5). Predicted: mean and 2.5--97.5th percentiles of Canary $-$ QE standard in the NISQ simulation.}
\label{tab:h1}
\begin{adjustbox}{max width=\linewidth}
\begin{tabular}{llllllll}
\hline
Parameter & Comparator & Sandwich & n & Bias [95\% CI] & 95\% LoA ($\pm$CI) & 2.5--97.5th pct. & Predicted (in silico) \\
\hline
$T_1$ (\%) & QE default & mean(C1,C2) $-$ QE1 & 154 & 16.0 [12.1, 19.8] & $-$31.8 to 63.7 ($\pm$6.7) & $-$23.2 to 67.0 & $-$1.47; $-$24.5 to 18.8 \\
$T_1$ (\%) & QE default & mean(C2,C3) $-$ QE2 & 154 & 16.1 [12.1, 20.1] & $-$32.9 to 65.1 ($\pm$6.9) & $-$24.1 to 64.7 & $-$1.47; $-$24.5 to 18.8 \\
$T_1$ (\%) & QE, floor fixed & mean(C1,C2) $-$ QE1 & 154 & $-$0.118 [$-$2.87, 2.63] & $-$34.0 to 33.8 ($\pm$4.8) & $-$28.3 to 36.3 & $-$1.47; $-$24.5 to 18.8 \\
$T_1$ (\%) & QE, floor fixed & mean(C2,C3) $-$ QE2 & 154 & $-$1.57 [$-$4.10, 0.949] & $-$32.6 to 29.5 ($\pm$4.4) & $-$36.7 to 31.8 & $-$1.47; $-$24.5 to 18.8 \\
$T_2$ (\%) & QE default & mean(C1,C2) $-$ QE1 & 153 & $-$3.01 [$-$7.85, 1.83] & $-$62.4 to 56.4 ($\pm$8.4) & $-$64.6 to 61.8 & $-$2.04; $-$23.6 to 18.5 \\
$T_2$ (\%) & QE default & mean(C2,C3) $-$ QE2 & 153 & 0.313 [$-$4.19, 4.82] & $-$55.0 to 55.6 ($\pm$7.8) & $-$66.0 to 60.4 & $-$2.04; $-$23.6 to 18.5 \\
$\Delta\omega/2\pi$ (Hz) & QE default & mean(C1,C2) $-$ QE1 & 149 & 200 [$-$1,859, 2,260] & $-$24,736 to 25,136 ($\pm$3,567) & $-$21,575 to 31,745 & 119; $-$719 to 1,276 \\
$\Delta\omega/2\pi$ (Hz) & QE default & mean(C2,C3) $-$ QE2 & 149 & 955 [$-$853, 2,762] & $-$20,933 to 22,842 ($\pm$3,131) & $-$14,029 to 31,773 & 119; $-$719 to 1,276 \\
$\Delta\omega/2\pi$ (Hz) & QE default, within Canary range & mean(C1,C2) $-$ QE1 & 135 & 210 [$-$16.5, 437] & $-$2,399 to 2,820 ($\pm$393) & $-$2,453 to 4,409 & 119; $-$719 to 1,276 \\
$\Delta\omega/2\pi$ (Hz) & QE default, within Canary range & mean(C2,C3) $-$ QE2 & 136 & 269 [$-$214, 752] & $-$5,313 to 5,851 ($\pm$836) & $-$3,659 to 4,416 & 119; $-$719 to 1,276 \\
$\varepsilon$ (\%) & QE default & mean(C1,C2) $-$ QE1 & 154 & $-$92.4 [$-$105, $-$80.2] & $-$242 to 57.3 ($\pm$21) & $-$178 to 76.3 & 2.91; $-$65.3 to 82.3 \\
$\varepsilon$ (\%) & QE default & mean(C2,C3) $-$ QE2 & 153 & $-$91.7 [$-$105, $-$78.7] & $-$252 to 68.2 ($\pm$23) & $-$180 to 80.8 & 2.91; $-$65.3 to 82.3 \\
$\varepsilon$ (\%) & QE, floor fixed & mean(C1,C2) $-$ QE1 & 154 & $-$9.68 [$-$14.0, $-$5.40] & $-$62.5 to 43.1 ($\pm$7.4) & $-$54.6 to 54.3 & 2.91; $-$65.3 to 82.3 \\
$\varepsilon$ (\%) & QE, floor fixed & mean(C2,C3) $-$ QE2 & 153 & $-$14.3 [$-$18.2, $-$10.3] & $-$62.9 to 34.4 ($\pm$6.9) & $-$55.8 to 46.4 & 2.91; $-$65.3 to 82.3 \\
\hline
\end{tabular}
\end{adjustbox}
\end{table*}

\begin{table*}[!t]
\centering
\footnotesize
\caption{Repeatability of each method between repeats about 20 minutes apart (real drift included) and whether it explains the Canary $-$ QE spread: if the two methods disagree only through their own noise and drift, the SD of mean(C1,C2) $-$ QE1 is about $\surd$(SD$^2$(C1$\to$C2)/4 + SD$^2$(QE1$\to$QE2)/2). Robust SD = 1.4826 $\times$ MAD.}
\label{tab:h2}
\begin{adjustbox}{max width=\linewidth}
\begin{tabular}{llllllll}
\hline
Parameter & QE analysis & Robust SD, C1$\to$C2 & Robust SD, QE1$\to$QE2 & Predicted SD of Canary $-$ QE & Observed SD of Canary $-$ QE & Median $|$change$|$ C1$\to$C2 & Median $|$change$|$ QE1$\to$QE2 \\
\hline
$T_1$ (\%) & QE default & 14.4 & 19.6 & 15.6 & 20.4 & 9.85 & 14.5 \\
$T_1$ (\%) & QE, floor fixed & 14.4 & 14.1 & 12.3 & 11.3 & 9.85 & 9.55 \\
$T_2$ (\%) & QE default & 14.1 & 21.2 & 16.6 & 23.4 & 10.2 & 15.6 \\
$\Delta\omega/2\pi$ (Hz) & QE default, within Canary range & 730 & 693 & 611 & 527 & 481 & 448 \\
$\varepsilon$ (\%) & QE default & 19.8 & 38.6 & 29.1 & 60.2 & 14.5 & 26.1 \\
$\varepsilon$ (\%) & QE, floor fixed & 19.8 & 8.05 & 11.4 & 18.9 & 14.5 & 5.49 \\
\hline
\end{tabular}
\end{adjustbox}
\end{table*}

\begin{table*}[!t]
\centering
\footnotesize
\caption{Drift, error-bar and model-fit tests. Drift: for qubits whose two Canary checks differ by more than three combined standard errors, a drifting qubit puts QE1 (measured in between) between them. $|$z$|$ between repeats tests Canary's error bars where drift is small ($\varepsilon$) and shows drift where it is not ($T_1$, $\Delta\omega$). $\chi$$^2$ limits as in the simulation (nominal 1.25\% over limit for a correct model). Last column: agreement with QE (floor fixed for $T_1$ and $\varepsilon$) on qubits whose Canary fit passes vs is over its $\chi$$^2$ limit in C1.}
\label{tab:h3}
\begin{adjustbox}{max width=\linewidth}
\begin{tabular}{llllllll}
\hline
Parameter & Changes C1$\to$C2 $>$ 3$\sigma$ & QE1 between C1 and C2: large / small change & Mean change C1$\to$C2 [95\% CI] & $|$z$|$ $\leq$ 2, C1$\to$C2 / C2$\to$C3 (nominal 95.4\%) & $\chi$$^2$ over limit, C1/C2/C3 & $\chi$$^2$ over limit, simulated (Table S4) & Median $|$Canary $-$ QE$|$: fits pass / over limit \\
\hline
$T_1$ (\%) & 27/154 & 12/27 (44\%) / 20/127 (16\%) & $-$2.10 [$-$5.23, 1.03] & 70.8\% / 62.3\% & 12\% / 11\% / 14\% & 1.8\% & 7.11 / 15.6 \\
$T_2$ (\%) & 8/153 & 2/8 (25\%) / 27/145 (19\%) & 0.507 [$-$2.88, 3.89] & 90.2\% / 79.7\% & 6\% / 8\% / 3\% & 1.2\% & 15.4 / 28.8 \\
$\Delta\omega/2\pi$ (Hz) & 71/154 & 37/68 (54\%) / 15/81 (19\%) & 61.3 [$-$421, 544] & 42.2\% / 31.2\% & 26\% / 22\% / 30\% & 24.0\% & 286 / 715 \\
$\varepsilon$ (\%) & 4/154 & 0/4 (0\%) / 2/150 (1\%) & $-$0.0227 [$-$4.12, 4.08] & 92.9\% / 90.2\% & 1\% / 2\% / 3\% & 2.2\% & 16.4 / 12.4 \\
\hline
\end{tabular}
\end{adjustbox}
\end{table*}

\begin{table*}[!t]
\centering
\footnotesize
\caption{Gate error against IBM's own published sx gate error (IBM's randomized benchmarking~\cite{IBMqpuinfo}, measured about 12 h before the run; not independent of drift since then).}
\label{tab:h4}
\begin{adjustbox}{max width=\linewidth}
\begin{tabular}{lllll}
\hline
Method & Median $\varepsilon$ & Median ratio to IBM [IQR] & Bias vs IBM, \% [95\% CI] & 95\% LoA vs IBM (\%) \\
\hline
Canary C1 & 2.246e-04 & 0.96 [0.79, 1.15] & $-$4.19 [$-$10.4, 1.99] & $-$80.3 to 71.9 \\
Canary C2 & 2.177e-04 & 0.96 [0.80, 1.15] & $-$4.23 [$-$10.9, 2.41] & $-$86.0 to 77.5 \\
QE1 default & 9.828e-04 & 3.90 [1.84, 6.69] & 91.2 [78.7, 104] & $-$63.8 to 246 \\
QE1 floor fixed & 2.487e-04 & 1.10 [0.89, 1.32] & 5.68 [$-$0.891, 12.3] & $-$75.3 to 86.6 \\
QE2 floor fixed & 2.580e-04 & 1.10 [0.92, 1.31] & 7.89 [1.03, 14.7] & $-$76.5 to 92.3 \\
IBM calibration (sx gate error) & 2.305e-04 & 1 & -- & -- \\
\hline
\end{tabular}
\end{adjustbox}
\end{table*}

\begin{table*}[!t]
\centering
\footnotesize
\caption{$\Delta\omega$ outside Canary's design range. Canary's Ramsey probe resolves $|$$\Delta\omega$$|$ $<$ 0.9$\pi$/$\tau_{\min}$ ($\tau_{\min}$: its shortest Ramsey delay, set by the $T_2$ prior); beyond it the estimate aliases by multiples of 1/$\tau_{\min}$ or stops at the limit. QE's Ramsey (delays 1--49 $\mu$s with a 100 kHz offset) resolves about $-$100 to $+$150 kHz in QE's sign convention.}
\label{tab:h5}
\begin{adjustbox}{max width=\linewidth}
\begin{tabular}{ll}
\hline
Quantity & Value \\
\hline
Canary unambiguous range $|$$\Delta\omega/2\pi$$|$ (median, min--max over qubits) & 28,079 Hz (6,926--295,276 Hz) \\
Qubits whose QE1 detuning lies beyond Canary's range & 14/149 (9\%) \\
of these, Canary's value off by more than 3 kHz & 13 \\
Canary values at the range limit (any check) & 17 \\
GREEN reports on these qubits (C1--C3); of them off by more than 3 kHz from the nearest QE run & 6/42; 5 (21.1--47.2 kHz) \\
Median $|$Canary $-$ QE1$|$ within range / beyond range & 312 Hz / 32,805 Hz \\
\hline
\end{tabular}
\end{adjustbox}
\end{table*}

\begin{table*}[!t]
\centering
\footnotesize
\caption{Cost of each run on 154 qubits. QPU: IBM's measured usage. IBM-side: merged created-to-finished time of the run's jobs (queue included); classical = wall $-$ IBM-side (circuit generation, transpilation, upload, download, analysis on one laptop). Queue time depends on IBM's load and is not a property of the method.}
\label{tab:h6}
\begin{adjustbox}{max width=\linewidth}
\begin{tabular}{lllllllll}
\hline
Run & Shots per qubit & Jobs & QPU (s) & Classical (s) & IBM-side (s) & Queue (s) & Wall (s) & CPU (s) \\
\hline
C1 & 8,640 & 1 & 15.0 & 284 & 248 & 1.8 & 531 & 278 \\
QE1 & 92,000 & 4 & 63.0 & 589 & 146 & 5.7 & 735 & 578 \\
C2 & 8,640 & 1 & 15.0 & 287 & 255 & 1.8 & 542 & 280 \\
QE2 & 92,000 & 4 & 63.0 & 643 & 156 & 6.0 & 799 & 625 \\
C3 & 8,640 & 1 & 15.0 & 268 & 904 & 237 & 1,171 & 276 \\
\hline
\end{tabular}
\end{adjustbox}
\end{table*}

\begin{table*}[!t]
\centering
\footnotesize
\caption{Drift on ibm\_kingston over the sandwich (Fig.~\ref{fig:drift}). Changed: Canary's three checks differ beyond their error bars (Cochran's Q referred to $\chi^2$ with 2 dof, on the error bars canary.compare uses; Holm over every qubit and parameter). Spearman $\rho$: per qubit, QE's change QE2 $-$ QE1 against Canary's change over the same interval (its trajectory interpolated linearly to the times of QE's jobs); 95\% CI from Fisher's z transform with the standard error of Fieller et al. $\surd$(1.06/(n $-$ 3)), Holm over the four parameters. Disagreement: (Canary change $-$ QE change) / combined standard error; SD 1 and 95\% within $\pm$2 if both tools see the same change and their error bars are right. QE: floor-fixed refits for $T_1$ and $\varepsilon$; $\Delta\omega$ only where both QE values lie inside Canary's range.}
\label{tab:h7}
\begin{adjustbox}{max width=\linewidth}
\begin{tabular}{lllllll}
\hline
Parameter & n & Changed over C1--C3 (Canary) & Spearman $\rho$ [95\% CI] & p (Holm) & Disagreement SD (robust) & $|$z$|$ $\leq$ 2 (\%) \\
\hline
$T_1$ & 154 & 24/154 & +0.26 [+0.10, +0.40] & 3.4e-03 & 2.22 (2.06) & 72 \\
$T_2$ & 153 & 14/153 & +0.26 [+0.10, +0.41] & 3.4e-03 & 1.06 (1.08) & 93 \\
$\Delta\omega/2\pi$ & 133 & 68/133 & +0.50 [+0.36, +0.62] & 3.0e-09 & 5.11 (2.33) & 61 \\
$\varepsilon$ & 153 & 3/153 & +0.14 [$-$0.02, +0.30] & 7.9e-02 & 1.11 (0.90) & 95 \\
\hline
\end{tabular}
\end{adjustbox}
\end{table*}

\begin{table*}[!t]
\centering
\footnotesize
\caption{Do Canary's alarms hold up? Each tool's own change over the same interval (QE1 to QE2; Canary interpolated to QE's job times, as in Table H7) is flagged when it exceeds its standard error (two-sided z, Holm over every qubit and parameter, per tool). A Canary flag QE could not see (a change outside QE's window) is not counted here. Chance: the share QE flags among all qubits. QE is not ground truth: its error bars are as reported.}
\label{tab:h8}
\begin{adjustbox}{max width=\linewidth}
\begin{tabular}{lllllll}
\hline
Parameter & n & Flagged: Canary / QE / both & QE also flagged, of Canary's flags [95\% CI] & Chance (QE's flag rate) & Same direction & Fisher p (one-sided) \\
\hline
$T_1$ & 154 & 8 / 39 / 7 & 7/8 (88\%) [47, 100] & 25\% & 7/7 & 2.8e-04 \\
$T_2$ & 153 & 5 / 7 / 4 & 4/5 (80\%) [28, 99] & 5\% & 4/4 & 7.8e-06 \\
$\Delta\omega/2\pi$ & 133 & 38 / 55 / 25 & 25/38 (66\%) [49, 80] & 41\% & 23/25 & 3.2e-04 \\
$\varepsilon$ & 153 & 2 / 2 / 2 & 2/2 (100\%) [16, 100] & 1\% & 2/2 & 8.6e-05 \\
\hline
\end{tabular}
\end{adjustbox}
\end{table*}

\begin{table*}[!t]
\centering
\footnotesize
\caption{Canary's health verdicts on the 154 qubits of ibm\_kingston, and why qubits were YELLOW: a probe's $\chi$$^2$/dof over its limit, $T_2$* and $T_2$ differing by more than 20\% of $T_2$ (slow frequency noise), or both. Last column: YELLOW qubits whose probe was over its limit, per probe.}
\label{tab:h9}
\begin{adjustbox}{max width=\linewidth}
\begin{tabular}{llllllll}
\hline
Check & GREEN & YELLOW & RED & YELLOW: fit over limit only & YELLOW: $T_2$*/$T_2$ rule only & YELLOW: both & Probes over limit ($T_1$ / Ramsey / echo / RB) \\
\hline
C1 & 54 & 99 & 1 & 21 & 41 & 37 & 19 / 39 / 9 / 1 \\
C2 & 65 & 88 & 1 & 7 & 36 & 45 & 17 / 33 / 11 / 3 \\
C3 & 57 & 96 & 1 & 20 & 30 & 46 & 20 / 45 / 4 / 5 \\
\hline
\end{tabular}
\end{adjustbox}
\end{table*}

\clearpage


\end{document}